\documentclass[letterpaper,11pt]{article}
\usepackage[margin=1in]{geometry}
\usepackage[T1]{fontenc}
\usepackage{newtxtext}
\usepackage{microtype}
\usepackage{placeins}
\usepackage[hyphens]{url}
\usepackage{graphicx}
\usepackage{natbib}
\usepackage{caption}
\usepackage{booktabs}
\usepackage{amsmath,amssymb,bm,amsthm}
\usepackage[hidelinks,bookmarksnumbered]{hyperref}
\hypersetup{pdftitle={Spectral Conformal Ranking for Pairwise Comparisons},pdfauthor={Xinyu Tian, Nan Lu}}

\newcommand{\calD}{\mathcal D}
\newcommand{\calC}{\mathcal C}
\newcommand{\calQ}{\mathcal Q}

\newcommand{\calE}{\mathcal E}
\newcommand{\bbP}{\mathbb P}

\newcounter{algorithm}

\title{\bfseries Spectral Conformal Ranking for Pairwise Comparisons}
\author{Xinyu Tian\textsuperscript{\rm 1}, Nan Lu\textsuperscript{\rm 2}\\[5pt]
    \small
    \textsuperscript{\rm 1}School of Statistics, University of Minnesota, Minneapolis, MN 55455, USA\\
    \small\textsuperscript{\rm 2}Department of Biostatistics, Epidemiology, and Informatics,\\
    \small University of Pennsylvania, Philadelphia, PA 19104, USA\\
    \small tianx@umn.edu, nanlu@upenn.edu
}
\date{\normalsize\itshape Extended version with \hyperref[app:proofs]{technical appendices}}

\begin{document}

\maketitle

\begin{abstract}
A leaderboard assigns ranks to all items, but a new vote reveals only which of two items won. We construct a set of ranks for each item and calibrate the sets using winner--loser pairs alone. Each candidate rank is scored by the smallest perturbation along a fitted Markov-chain path that attains it. Under exchangeability, split conformal calibration guarantees that the sets can place the next observed winner ahead of its loser with probability at least $1-\alpha$. In a controlled Bradley--Terry study at matched pairwise coverage, spectral costs yield shorter rank spans than score or rank distances when comparisons emphasize items with few training partners. Reversing the comparison frequencies reverses the advantage. At a common nominal level on Chatbot Arena, spectral sets are smaller on average, while score-gap resolves more matchups.
\end{abstract}

\section{Introduction}

Pairwise preference data are routine in AI systems.  Human evaluators compare language-model responses, recommender logs record which item a user selected, and benchmark platforms summarize model competitions by win rates.  These labels are easier to elicit than calibrated scores.  The summary shown to users, however, is usually rank-valued: a leaderboard, a plausible top set, or a rank interval for each item.

Language-model arenas make the problem concrete.  A point leaderboard can make adjacent systems look ordered even when future human battles remain noisy.  A calibrated rank display should answer a concrete leaderboard question while staying tied to the data stream that produced it: when a new comparison arrives, can the displayed sets place the observed winner above the observed loser?

This creates a mismatch for conformal calibration.  Split conformal prediction calibrates a score using held-out examples with observed responses \citep{VovkGammermanShafer2005}.  With winner--loser calibration pairs, the rank of either item is latent, so the observable residual must be defined at the pair level.

We propose \emph{pairwise-compatible ranking displays}.  The guarantee is attached to a future pairwise comparison, while the displayed object remains item-wise and rank-valued.  A rank-set display is locally compatible with a comparison $a\succ b$ if it can assign $a$ a better rank than $b$; it is globally compatible if such an assignment extends to a complete leaderboard with one rank per item.  The local event gives a fast pairwise score for large comparison streams, and the globally extendable event gives the corresponding full-leaderboard score when that structure is chosen before calibration.

The method first fits a spectral ranking kernel, for example by Rank Centrality \citep{NegahbanOhShah2017}.  For each item $i$ and rank $r$, it defines an intervention cost $d_i(r)$: the smallest allowed deformation of the fitted Markov chain that makes item $i$ attain rank $r$ in the stationary distribution.  Calibration then acts on this fixed cost table.  The local score asks at what radius a winner-loser relation is supported by two displayed item ranks; the global score uses the corresponding full-leaderboard extension.

For a leaderboard reader, strictly separated sets report a direction: ranks $\{1,2\}$ for one model and $\{3,4\}$ for another place the first ahead throughout the display. When the sets overlap, we leave the order open. What can be checked on the next vote is whether it contradicts a reported direction.

The distinction between a small set and a resolved comparison matters for evaluation. We therefore report both the number of admitted ranks and how often the sets separate two items. A controlled experiment compares rank spans at equal coverage while changing only the distribution of future matchups.

\section{Related Work}

\textbf{Pairwise ranking.}  Bradley--Terry--Luce and Plackett--Luce models remain standard for paired and ranked comparisons \citep{BradleyTerry1952,Plackett1975,Marden1995}.  Rank Centrality constructs a Markov chain from pairwise outcomes and ranks items by its stationary distribution \citep{NegahbanOhShah2017,TianShiShenSong2024,LuShiTian2025}; recent work studies recovery under limited comparisons and model mismatch \citep{PukdeeBalcanRavikumar2026}.

\textbf{Rank uncertainty.}  Classical paired-comparison uncertainty is model-based, including BTL rank-property inference \citep{LiuFangLu2023}, non-asymptotic uncertainty for BTL and spectral estimators \citep{GaoShenZhang2023}, and spectral inference for multiway comparisons \citep{FanLouWangYu2023}.  These methods infer latent worths or rank properties.  We instead calibrate a future pairwise display event under exchangeability.

\textbf{Conformal ranking and reliable recommendation.}  Conformal calibration and risk control connect predictions to observable outcomes \citep{LeiWasserman2014,AngelopoulosBatesFischLeiSchuster2024,BatesAngelopoulosLeiMalikJordan2021}.  Weakly supervised conformal inference already treats compatibility with partial labels, including pairwise ranking feedback \citep{CauchoisGuptaAliDuchi2024}.  Our global event specializes this weak-coverage principle to item-wise rank sets; the spectral intervention cost supplies the comparison-graph geometry.  \citet{ChatziStraitouriThejaswiGomezRodriguez2024} combine human and model comparisons for asymptotic coverage of a human-preference ranking.  \citet{FermanianHumbertBlanchard2025} use a known relative ranking of calibration items to infer ranks in an enlarged item set.  Here calibration observes winner--loser outcomes for a fixed item collection and controls compatibility with a future outcome.  Other ranking and recommendation constructions use different scores and feedback structures \citep{LiaoHuangJiaXiZengWei2026,AngelopoulosKrauthBatesWangJordan2023}.

\section{Pairwise-Compatible Rank Displays}

\subsection{Comparison Data}

Let the training set contain pairwise winner--loser observations and let $P_0$ be a Markov ranking kernel fitted from those comparisons.  In the experiments, $P_0$ is the Rank Centrality kernel: if item $j$ beats item $i$ often, the transition probability from $i$ to $j$ increases.  Let $\pi(P_0)$ be the stationary distribution and let $\widehat R_i$ be the rank of item $i$ under $\pi(P_0)$, with rank one best.

The calibration set is a separate collection
\[
\calD_{\rm cal}=\{(W_\ell,L_\ell)\}_{\ell=1}^m,
\]
where $W_\ell$ is the observed winner and $L_\ell$ is the observed loser.  Calibration examples are exchangeable with the future pairwise comparison conditional on training.  All choices of ranking kernel, intervention path, numerical grid, and rank projection are fixed before calibration labels are scored.

\subsection{Display Target}

For an item-wise display $\calC=\{C_i\}_{i=1}^n$, define the local observable compatibility event
\[
\calE_{\rm loc}(W,L;\calC)=
\left\{\exists r_W\in C_W,\ \exists r_L\in C_L:\ r_W<r_L\right\}.
\]
Let $\Pi(\calC)$ be the set of permutations $\rho$ of $\{1,\ldots,n\}$ such that $\rho_i\in C_i$ for every item.  The stronger globally extendable event is
\[
\calE_{\rm glob}(W,L;\calC)=
\left\{\exists \rho\in\Pi(\calC):\rho_W<\rho_L\right\}.
\]
For either event, chosen before calibration, the target is $\bbP\{\calE_\star(W_{\rm new},L_{\rm new};\calC)\}\ge1-\alpha$. Suppose the fit orders $A,B,C$, with sets $C_A=\{1,2\}$, $C_B=\{1,2,3\}$ and $C_C=\{2,3\}$. If $B$ beats $A$, then $B$'s fitted rank is $\widehat R_B=2$; candidate ranks $r_B=1$ and $r_A=2$ support the vote locally. The assignment $(\rho_A,\rho_B,\rho_C)=(2,1,3)$ extends that order to a full leaderboard. A different vote may have a different witnessing permutation.
A display that gives every item every rank accommodates every vote, yet leaves every pair unresolved. Even small sets can leave all pairs unresolved, as Proposition~1 shows. We measure how often a display orders two items by \emph{pairwise decisiveness}, the fraction of unordered pairs with strictly separated rank sets. We also report set size, rank span, connectedness, reachability and global feasibility.  Global feasibility asks whether $\Pi(\calC)$ is nonempty.

\textbf{Proposition 1 (coverage--semantics separation).}  For any $n>2$, the display $C_i=\{1,2\}$ for every item has local pairwise compatibility one under every possible winner--loser distribution and average set size two.  Yet $\Pi(\calC)=\emptyset$ and pairwise decisiveness is zero.  Thus local pairwise coverage and average size can leave the leaderboard unresolved.

\textit{Proof.}  For any observed winner $W$ and loser $L$, choose $r_W=1$ and $r_L=2$, giving local compatibility.  No permutation can assign more than two items to the two displayed ranks, so $\Pi(\calC)$ is empty when $n>2$.  Since all item-wise sets are identical, no unordered item pair is strictly separated.

Report $A$ ahead of $B$ only if their nonempty sets satisfy $\max C_A<\min C_B$. A vote for $B$ then violates local compatibility. By Proposition~2, the probability that the display orders the next pair and the vote contradicts that order is at most $\alpha$.

\textbf{Implications for true ranks.} Suppose the sets also cover all true ranks simultaneously: $R_i^\star\in C_i$ for every $i$. Then $\max C_A<\min C_B$ implies $R_A^\star<R_B^\star$. An item belongs to the true top $K$ if $\max C_i\le K$ and falls outside it if $\min C_i>K$.

\section{Spectral Conformal Calibration}

\subsection{Spectral Intervention Costs}

For each item $i$ and candidate rank $r$, define the ideal intervention cost
\[
d_i(r)=\inf\{\Delta(Q,P_0): Q\in\calQ_i,\ R_i(Q)=r\},
\]
where $\calQ_i$ is the destination-tilt family defined below, $R_i(Q)$ is the stationary rank of item $i$, and $\Delta$ is a Markov relative-entropy cost.  Assume $P_0$ is irreducible and aperiodic; finite tilts preserve its support and these properties.  Ranks use decreasing stationary mass with item index breaking ties.  Small $d_i(r)$ means that a small allowed intervention attains rank $r$; an unreachable rank has infinite cost.

The main construction uses a tractable one-dimensional destination tilt.  For $\lambda\in \mathbb R$,
\[
Q^{(i,\lambda)}_{ab}
=
\frac{P_{0,ab}\exp\{\lambda {\bf 1}(b=i)\}}
{\sum_c P_{0,ac}\exp\{\lambda {\bf 1}(c=i)\}} .
\]
Positive $\lambda$ increases transitions into item $i$ and tends to improve its rank; negative $\lambda$ tends to worsen it.  We use
\[
\Delta(Q,P_0)
=
\left[
2\sum_a \pi_a(Q)\sum_b Q_{ab}\log\frac{Q_{ab}}{P_{0,ab}}
\right]^{1/2}.
\]
Zero-mass KL terms equal zero; positive mass outside the support of $P_0$ has infinite cost.  Finite destination tilts preserve that support.
Destination tilting is a tractable alternative to a full constrained KL projection over all Markov kernels, which would require a rank-constrained active-set optimization.  \hyperref[app:bridge]{Appendix~C} also studies a row-scaling experiment for bridge-query regimes.  Reachability records which ranks a chosen itemwise path can express.

The path is exact for a row-local entropic subproblem.  Fix a source row $a$ with $P_{0,ai}\in(0,1)$ and a feasible desired destination mass $u\in(0,1)$ on item $i$.  Among all probability vectors $q$ satisfying $q_i=u$, the unique minimizer of $\sum_b q_b\log(q_b/P_{0,ab})$ has the exponential-tilt form above, with $\lambda$ chosen so that $q_i=u$.  Destination tilting is the minimum row-wise KL change that enforces a chosen increase or decrease in transition mass toward the target item.  The restriction is that all rows share one destination family and the rank constraint is met by searching along that family.

The dependence of spectral costs on the comparison graph follows from the sensitivity of the stationary distribution to destination tilting.  Assume $P_0$ is irreducible and aperiodic and define
$Z=(I-P_0+{\bf 1}\pi(P_0)^\top)^{-1}$.  At $\lambda=0$,
\[
\dot Q^{(i)}_{ab}=P_{0,ab}\{{\bf 1}(b=i)-P_{0,ai}\}.
\]
If $\eta^{(i)}=d\pi(Q^{(i,\lambda)})/d\lambda|_{\lambda=0}$, then
\[
\eta^{(i)\top}=\pi(P_0)^\top \dot Q^{(i)}Z,\qquad
\eta^{(i)\top}{\bf 1}=0 .
\]
Equivalently, $\eta^{(i)\top}(I-P_0)=\pi(P_0)^\top \dot Q^{(i)}$ with zero total mass.  The matrix $Z$ is the fundamental matrix of the chain, so the destination-tilt cost depends on how a local change affects the stationary distribution through the fitted transition kernel.  Score-gap uses the fitted stationary scores, and rank-radius uses the fitted order.  Spectral costs add this kernel-dependent itemwise geometry; rank projection supplies a training-only closure for ranks skipped by the one-dimensional path.

For a reversible kernel, the relative response simplifies to
\[
\left.\frac{d}{d\lambda}\log\frac{\pi_i(Q^{(i,\lambda)})}{\pi_j(Q^{(i,\lambda)})}\right|_{\lambda=0}
=1+P_{0,ii}-P_{0,ji},\quad j\ne i.
\]
Thus two kernels with identical stationary scores can respond differently to the same tilt. \hyperref[app:identity]{Appendix~A} derives the exact stationary distribution along this path. Which ranks enter the sets first depends on the tilt grid; how far the sets must expand to reach a given coverage depends on which pairs are compared.

We evaluate each intervention path on a fixed grid before calibration and assign infinite cost to unattained ranks. The resulting cost table determines which ranks are accessible at each radius.

\subsection{Rank Projection Chosen Before Calibration}

A one-dimensional path can skip ranks.  We use a training-only projection to make the displayed set robust to local rank instability.  For integer $k\ge 0$,
\[
d^{\rm proj}_{i,k}(r)=\min_{|s-r|\le k} d_i(s).
\]
The value of $k$ is fixed before calibration.  In the training-stability variant, we bootstrap the training comparisons, refit the ranking kernel, and compute rank displacements
\[
E_i^{(b)}=|\widehat R_i^{(b)}-\widehat R_i^{\rm full}|.
\]
The itemwise stability rule chooses the smallest $k$ such that at least a prespecified fraction of items have bootstrap rank displacement at most $k$ at a chosen bootstrap quantile.  This rule depends only on the training fold and auxiliary randomness fixed before calibration, so the conformal proof treats the projected score table as fixed.  Projection improves local reachability when skipped ranks are caused by training instability; remaining unreachable item-rank pairs keep infinite cost.

\subsection{Calibration Score and Guarantee}

For radius $q$, the rank set of item $i$ is
\[
C_i(q)=\{r: d^{\rm proj}_{i,k}(r)\le q\}.
\]
Without projection, $k=0$ and $d^{\rm proj}_{i,0}=d_i$.
For a calibration pair $W\succ L$, define the local and global radii
\[
\begin{aligned}
S_{\rm loc}(W,L)=\inf\{q:\;&\exists r_W\in C_W(q),\\
&\exists r_L\in C_L(q)\ \text{with } r_W<r_L\}.
\end{aligned}
\]
\[
S_{\rm glob}(W,L)=\inf\{q:\calE_{\rm glob}(W,L;\{C_i(q)\})\ \text{holds}\}.
\]
Choose $\star\in\{\mathrm{loc},\mathrm{glob}\}$ before calibration and let $\widehat q_\alpha$ be the $\lceil (m+1)(1-\alpha)\rceil$ order statistic of the corresponding calibration scores, with $\widehat q_\alpha=\infty$ if this index exceeds the calibration size.  The displayed rank set is $C_i(\widehat q_\alpha)$ for each item.

\textbf{Proposition 2 (pairwise display validity).}  Conditional on the training fold and all fixed design choices, suppose the calibration pairs and the future pair are exchangeable.  Then
\[
\bbP\{S_\star(W_{\rm new},L_{\rm new})\le \widehat q_{\alpha}\}\ge 1-\alpha .
\]
Equivalently, with probability at least $1-\alpha$, the displayed rank sets satisfy the chosen local or globally extendable compatibility event.  Probability is over calibration and the future comparison, conditional on training and fixed design choices.

\textit{Proof sketch (full proof in \hyperref[app:prop2]{Appendix~A}).}  After training, the score map $(W,L)\mapsto S_\star(W,L)$ is fixed.  Therefore the $m$ calibration scores and the future score are exchangeable.  The split-conformal quantile gives the displayed event by the standard rank argument.  The event $S_\star(W,L)\le q$ is exactly $\calE_\star(W,L;\{C_i(q)\})$ by definition.

\textbf{Corollary 1 (finite-batch validity).}  Suppose a deployment will evaluate a pre-specified number $K$ of future pairwise comparisons from the same comparison stream as the calibration pairs, and each future pair is exchangeable with the calibration pairs conditional on training and fixed design choices.  Construct the display with the conformal radius $\widehat q_{\alpha/K}$ computed at level $\alpha/K$.  Then
\[
\bbP\left\{
\bigcap_{t=1}^K
\calE_\star(W_t,L_t;\{C_i(\widehat q_{\alpha/K})\})
\right\}\ge 1-\alpha .
\]
\textit{Proof sketch (full proof in \hyperref[app:cor1]{Appendix~A}).}  Proposition~2 gives failure probability at most $\alpha/K$ for each future draw. The union bound gives the result even when the $K$ draws are dependent.

For a prespecified matchup, such as the pair straddling the top-three cutoff, the same argument applies when calibration and future votes are exchangeable within that matchup.

\subsection{Practical Algorithm}

\begin{center}
\small
\refstepcounter{algorithm}\label{alg:ranksets}
\noindent\fbox{\begin{minipage}{0.93\columnwidth}
\textbf{Algorithm~\thealgorithm: Pairwise-calibrated rank sets}

\textbf{Input:} training pairs, calibration pairs, intervention family, level $\alpha$.

1. Fit a Markov ranking kernel $P_0$ from training pairs.

2. Compute $d_i(r)$ for every item and rank by scanning the fixed spectral intervention path.

3. Use a prespecified $k$ or choose it by training bootstrap. Compute $d^{\rm proj}_{i,k}$, with $k=0$ for no projection.

4. Compute the chosen local or globally extendable pairwise compatibility score for each calibration pair.

5. Set $q=\widehat q_\alpha$ for one future comparison or $q=\widehat q_{\alpha/K}$ for a prespecified batch of $K$ comparisons from the same stream.

6. Output $C_i(q)$ together with average set size, empty-set, connectedness, and reachability summaries.
\end{minipage}}
\end{center}

Building the cost table once per fit costs $O(G(T+1)n^3)$ for $n$ items, $G$ tilts per item and at most $T$ dense power iterations per solve. Afterward, local scoring costs $O(n)$ per pair; enumerating rank pairs and testing for a matching gives an $O(n^5\log n)$ worst-case global score (\hyperref[app:complexity]{Appendix~B}). With 501 tilts on an i7-13620H, serial builds on single-seed synthetic graphs of 100 and 200 items took 37.1 and 285.0 seconds. Four workers with one BLAS thread each and warm starts took 20.7 and 72.0 seconds. In a separate three-seed benchmark, scoring 128 comparisons took 0.013 and 0.024 seconds locally versus 5.83 and 30.28 seconds globally.

\section{Experiments}

\subsection{Experimental Setup}

The synthetic study uses Bradley--Terry comparisons in dense 10-item, dense 20-item, and sparse 20-item settings.  The real-data examples cover three sources of human preferences.  SUSHI uses the ten-item complete-ranking release with respondent-level PrefLib splits \citep{Kamishima2003,KamishimaKazawaAkaho2010,MatteiWalsh2013}: training rankings are converted to pairwise comparisons, while calibration, validation, and test use one random pair per respondent.  MT-Bench uses expert judgments over six LLMs \citep{ChiangEtAl2024ChatbotArena,LMSYSMTBenchHumanJudgments}; Chatbot Arena uses public battle outcomes after ties are removed \citep{ChiangEtAl2024ChatbotArena,LMArenaHumanPreference55K}.  The main table uses 1200/600/350/350 MT-Bench pair-level splits and 5000/2000/1000/1000 Arena pair-level splits.  These splits evaluate the sampled comparison stream; \hyperref[app:blocks]{Appendix~C} reports block-level prompt checks.  Full-data Rank Centrality orderings are descriptive references.

\begin{figure}[!htbp]
\centering
\includegraphics[width=\textwidth]{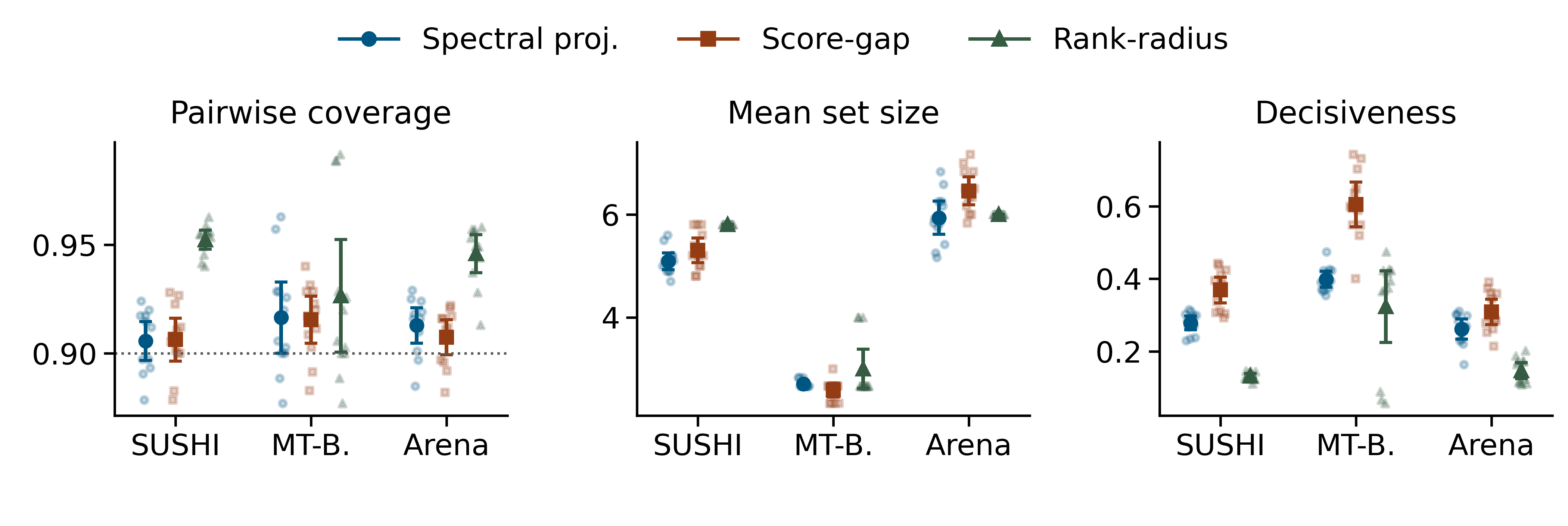}
\caption{Real-data comparison at the fixed conformal target 0.90, using the same observations as Table~\ref{tab:semantic-real}.  Faint points are individual splits; error bars are Student-$t$ 95\% intervals for the mean over 12 random splits, conditional on each observed dataset.  Panels show test-pair coverage, average set size, and weighted decisiveness.}
\label{fig:real-data-main}
\end{figure}

\begin{figure}[!htbp]
\centering
\includegraphics[width=\textwidth]{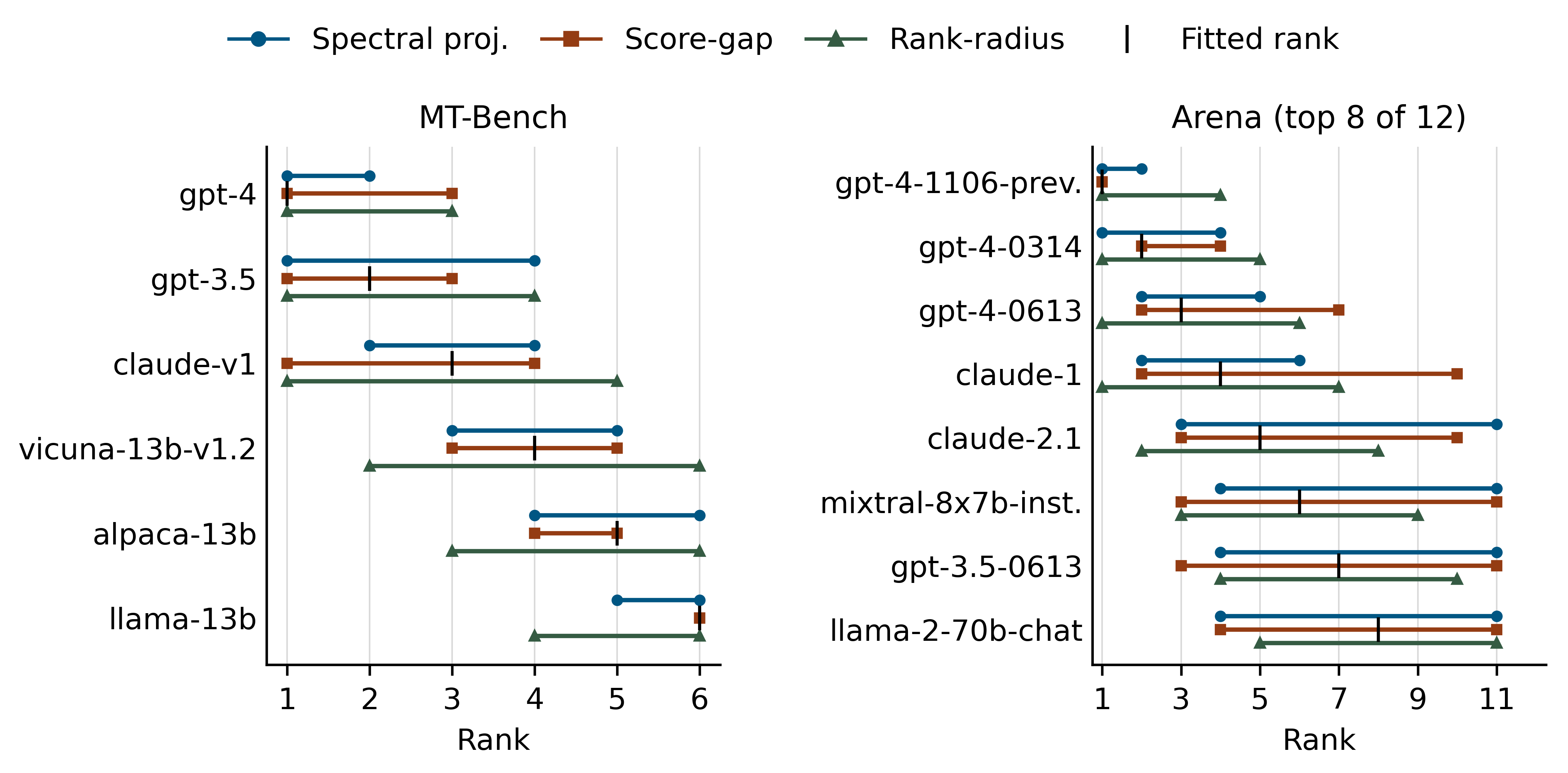}
\caption{Representative calibrated rank sets for MT-Bench and Chatbot Arena at target 0.90.  Horizontal segments show the displayed rank span for spectral projection, score-gap, and rank-radius; black ticks mark the fitted Rank Centrality order.  The Arena panel shows the top eight fitted models for readability.  The plotted sets in this split are connected, so each segment equals the exact displayed set.}
\label{fig:leaderboard-rank-sets}
\end{figure}

On the three preference datasets, we fix nominal pairwise coverage at 90\% (Figures~\ref{fig:real-data-main} and~\ref{fig:leaderboard-rank-sets}) and compare all three methods over twelve random splits (Table~\ref{tab:semantic-real}).

Rank-radius charges $|r-\widehat R_i|$; score-gap charges $|\log\widehat\pi_i-\log\widehat\pi_{(r)}|$, where $(r)$ denotes the item fitted at rank $r$. Each calibrates its own scores on the same pairs. Destination tilting uses 501 grid points on $[-7,7]$. The synthetic stability variant selects $k$ by training bootstrap. In the fixed-level real-data table spectral uses $k=1$ and the baselines use $k=0$; the matched simulation below uses $k=1$ for all three.

\begin{table}[!htbp]
\centering
\small
\setlength{\tabcolsep}{4pt}
\begin{tabular}{llrrrr}
\toprule
Scenario & Method & Pair cov. & Avg. size & Ref. rank cov. & Reach.\\
\midrule
$n=10$ dense & Dest. tilt & 0.909 (0.018) & 3.78 (0.55) & 0.967 & 0.898\\
$n=10$ dense & Dest. stab-item & 0.919 (0.020) & 3.96 (0.43) & 1.000 & 1.000\\
$n=10$ dense & Rank-radius & 0.935 (0.014) & 4.40 (0.00) & 1.000 & 1.000\\
$n=10$ dense & Score-gap & 0.909 (0.015) & 4.32 (0.44) & 1.000 & 1.000\\
$n=20$ dense & Dest. tilt & 0.911 (0.012) & 5.46 (0.70) & 0.792 & 0.702\\
$n=20$ dense & Dest. stab-item & 0.913 (0.013) & 6.88 (0.60) & 1.000 & 1.000\\
$n=20$ dense & Rank-radius & 0.927 (0.017) & 7.47 (0.83) & 1.000 & 1.000\\
$n=20$ dense & Score-gap & 0.913 (0.006) & 7.38 (0.39) & 1.000 & 1.000\\
$n=20$ sparse & Dest. tilt & 0.904 (0.023) & 5.03 (0.75) & 0.738 & 0.698\\
$n=20$ sparse & Dest. stab-item & 0.957 (0.026) & 8.34 (1.56) & 0.950 & 1.000\\
$n=20$ sparse & Rank-radius & 0.923 (0.016) & 6.80 (0.74) & 0.875 & 1.000\\
$n=20$ sparse & Score-gap & 0.904 (0.022) & 6.69 (0.63) & 0.906 & 1.000\\
\bottomrule
\end{tabular}
\caption{Synthetic Bradley--Terry results at target 0.90.  Values are means with standard deviations in parentheses for pairwise compatibility and average set size.  Reference rank coverage is available because synthetic latent ranks are known.}
\label{tab:synthetic-aaai}
\end{table}

\subsection{Results}
In the sparse 20-item setting, unprojected tilts cover 90.4\% of new comparisons but only 73.8\% of true item ranks (Table~\ref{tab:synthetic-aaai}). Training-based enlargement raises the latter to 95.0\%, with mean size increasing from 5.03 to 8.34. In a separate semi-synthetic Arena experiment with fixed outcome noise, increasing training comparisons from 300 to 19,200 raises individual true-rank coverage from 81.7\% to 100\% at fixed $k=1$. With training-bootstrap enlargement, mean span falls from 8.13 to 5.41 (\hyperref[app:training]{Appendix~C}). Thus training information affects the display even at the same noise level.

\textbf{Bridges between groups.} For dense groups linked by few edges, we retrospectively compared operating points with at least 90\% test coverage. An alternative spectral path gave the smallest sets in 10 of 12 settings where future comparisons crossed groups. With the main destination tilt and common one-rank enlargement, bridge-only comparisons in blocks of three or four give similar sizes for spectral and score-gap.

\begin{table}[!htbp]
\centering
\small
\setlength{\tabcolsep}{3.5pt}
\begin{tabular}{llrrrrrr}
\toprule
Data & Method & Test cov. & Global cov. & Avg. size & U-Dec. & W-Dec. & GF\\
\midrule
SUSHI & Spectral proj. & 0.906 (0.014) & 0.906 & 5.09 (0.26) & 0.27 & 0.28 & 1.00\\
SUSHI & Rank-radius & 0.952 (0.007) & 0.952 & 5.80 (0.00) & 0.13 & 0.13 & 1.00\\
SUSHI & Score-gap & 0.906 (0.015) & 0.906 & 5.30 (0.38) & 0.37 & 0.37 & 1.00\\
MT-Bench & Spectral proj. & 0.916 (0.026) & 0.916 & 2.71 (0.08) & 0.38 & 0.40 & 1.00\\
MT-Bench & Rank-radius & 0.926 (0.041) & 0.926 & 3.00 (0.60) & 0.32 & 0.32 & 1.00\\
MT-Bench & Score-gap & 0.915 (0.017) & 0.915 & 2.58 (0.21) & 0.59 & 0.61 & 1.00\\
Arena & Spectral proj. & 0.913 (0.013) & 0.913 & 5.94 (0.51) & 0.28 & 0.26 & 1.00\\
Arena & Rank-radius & 0.946 (0.014) & 0.946 & 6.00 (0.00) & 0.23 & 0.15 & 1.00\\
Arena & Score-gap & 0.907 (0.013) & 0.907 & 6.46 (0.43) & 0.31 & 0.31 & 1.00\\
\bottomrule
\end{tabular}
\caption{Rank sets on three preference datasets at $\alpha=0.10$. We fit the kernel on training pairs, calibrate the radius on held-out pairs and evaluate the sets on test pairs.  Parentheses are split-level standard deviations.  Avg. size is mean set cardinality.  U-Dec. averages strict separation uniformly over unordered item pairs; W-Dec. weights pairs by their test frequency.  GF is perfect-matching feasibility.}
\label{tab:semantic-real}
\end{table}

\textbf{When does a full ranking matter?} If every set contains its fitted rank and both valid immediate neighbors, each locally supported pair extends to a full permutation: all other items can stay within one position of their fitted ranks (proof in \hyperref[app:adjacent]{Appendix~A}). This holds at every radius for zero fitted-rank costs and $k\ge1$. Feasibility of the fitted permutation alone is weaker. In a separate ablation with $k=0$, 8,001 tilts and contiguous sets, global compatibility binds in 88 of 240 fits emphasizing items with few partners. At nominal 90\%, global instead of local calibration raises global test coverage from 89.68\% to 91.04\% and mean size from 4.498 to 4.650.

On MT-Bench, score-gap resolves 61\% of test matchups versus 40\% for spectral at nearly identical pairwise coverage (91.5\% and 91.6\%). With six models, enlarging every fitted rank by one already gives mean size at least $8/3$ at radius zero. With common enlargement and refined paths, nine of twelve splits return these bands for all three methods; weighted decisiveness is similar on average (spectral 0.402, score-gap 0.399). On Arena, spectral sets have smaller cardinality in Table~\ref{tab:semantic-real}, yet score-gap resolves more matchups.

\textbf{Efficiency at equal coverage.} Six items form a clique; six others each have two training partners in the clique. We train uniformly on edges. Holding each fit fixed, we change only which pairs are compared next: pair probabilities are proportional to the product of the two training degrees or its reciprocal. We evaluate 240 Bradley--Terry fits (two training sizes, three layouts, two signal levels, 20 seed blocks). For each fit and method, we use the known pair and outcome probabilities to interpolate between adjacent thresholds and compare mean spans at exactly 90\% population pairwise coverage.

At equal coverage, spectral costs yield the shortest rank spans when comparisons concentrate on items with few training partners. With 501 tilts for the spectral method and $k=1$ for all three methods, mean spans are 4.445 (spectral), 4.850 (score-gap) and 4.955 (rank-radius). Paired 95\% intervals over seed blocks for spectral minus baseline are $[-0.452,-0.359]$ and $[-0.548,-0.472]$, respectively. Span counts every position between the endpoints, including skipped ranks.

Score-gap yields the shortest spans when comparisons favor well-connected items (5.645, 4.856 and 4.975 in the same method order), when pairs are sampled uniformly (5.066, 4.943 and 5.044) and when comparisons follow training edges (5.652, 4.995 and 5.132). Two items with the same score gap or rank distance can have different spectral costs because their comparison partners differ.

\textbf{Choosing a cost before calibration.} The training comparisons provide a diagnostic for choosing between spectral and score-gap costs. We first find the mean set size at which score-gap accommodates 90\% of the observed training outcomes, counting repeated outcomes by frequency. At that size, the diagnostic favors the method that accommodates a larger share of training outcomes. A tie gives no preference. We then calibrate the chosen cost on fresh pairs.

For the real datasets, we trace coverage against mean size across all attainable calibration order statistics, using 501 tilts for spectral and $k=1$ for all methods. At 90\% coverage on the split-averaged empirical curves, the mean sizes (spectral, score-gap, rank-radius) are $(4.979,4.985,4.928)$ on SUSHI and $(5.625,5.450,5.199)$ on Arena. Rank-radius has the smallest mean on both. Paired 95\% intervals for spectral minus rank-radius are $[-0.034,0.180]$ on SUSHI and $[0.169,0.664]$ on Arena. On MT-Bench the spectral curve starts at 91.05\%, so a three-way comparison at 90\% would require extrapolation. These retrospective comparisons match observed coverage, whereas Table~\ref{tab:semantic-real} fixes the nominal level.

\FloatBarrier
\section{Discussion and Conclusion}

On Arena, the spectral sets order the two models in about 26\% of test matchups. In 5.8\% of all test matchups, the sets order the models and the vote goes the other way. Proposition~2 bounds the probability of this joint event across the full stream of comparisons. The same sets also show which models lie entirely on one side of a top-$K$ cutoff and which straddle it.

The split conformal guarantee is marginal over the future pair distribution, so reliability can vary by item, graph degree, and pairwise margin.  When identifiers for prompts, respondents, or traffic sources are available, calibration should be split and checked at that unit; a live arena should recalibrate under drift.  The one-parameter destination-tilt path keeps the cost table simple.  Fuller entropic Markov projections would be more expressive but computationally heavier.  Spectral perturbations thus translate the structure of the comparison graph into rank sets for individual items, calibrated against future pairwise outcomes.

\FloatBarrier

\clearpage
\appendix
\renewcommand{\thefigure}{S\arabic{figure}}
\renewcommand{\thetable}{S\arabic{table}}
\renewcommand{\theHfigure}{supp.\arabic{figure}}
\renewcommand{\theHtable}{supp.\arabic{table}}
\setcounter{figure}{0}
\setcounter{table}{0}
\raggedbottom
\begin{center}
{\Large\bfseries Technical Appendices}
\end{center}
\begingroup
\noindent\hyperref[app:proofs]{A\quad Proofs}\dotfill\pageref{app:proofs}\par
\noindent\hyperref[app:construction]{B\quad Intervention, cost construction, and projection}\dotfill\pageref{app:construction}\par
\noindent\hyperref[app:experiments]{C\quad Experiment details}\dotfill\pageref{app:experiments}\par
\endgroup
\section{Proofs}\label{app:proofs}

\paragraph{Proposition 1.}\phantomsection\addcontentsline{toc}{subsection}{Proposition 1}

\begin{proof}
For every item $i$, set $C_i=\{1,2\}$.  For any ordered winner--loser pair
$(W,L)$, the ranks $r_W=1\in C_W$ and $r_L=2\in C_L$ satisfy $r_W<r_L$.
Thus the local compatibility event holds for every possible pair, independently
of the pair distribution.  The local pairwise compatibility probability is
therefore one, and the average displayed set size is exactly two.

The same display has no feasible full leaderboard when $n>2$.  Indeed, a
permutation $\rho$ of $\{1,\ldots,n\}$ cannot satisfy $\rho_i\in C_i$ for all
items because the union of the admissible ranks contains only two distinct
values.  Hence $\Pi(\calC)=\emptyset$.  The display also resolves no pair under
the decisiveness summary: for every pair $i,j$, $C_i=C_j=\{1,2\}$, so neither
$\max C_i<\min C_j$ nor $\max C_j<\min C_i$ can hold.  This establishes that
local pairwise coverage and small average cardinality do not by themselves
imply full-leaderboard feasibility or decisive rank separation.
\end{proof}

\phantomsection\label{app:prop2}
\paragraph{Proposition 2.}\phantomsection\addcontentsline{toc}{subsection}{Proposition 2}

\begin{proof}
Condition on the training fold and on all design choices made without using
calibration labels: the ranking kernel, intervention family, intervention grid,
numerical tolerances, the choice of local or globally extendable score, and any
training-only rank projection.  After this conditioning, the item--rank cost
table is fixed.  The table may take values in $[0,\infty]$, since ranks not
reached by a finite intervention grid can be assigned cost $+\infty$.

For an ordered pair $(W,L)$, define $S_\star(W,L)$ from this fixed cost table.
For the local score, $S_\star(W,L)$ is the smallest radius $q$ for which there
exist $r_W\in C_W(q)$ and $r_L\in C_L(q)$ with $r_W<r_L$.  For the globally
extendable score, it is the smallest radius $q$ for which some permutation
$\rho$ satisfies $\rho_i\in C_i(q)$ for every item and $\rho_W<\rho_L$.
Therefore $S_\star$ is a deterministic measurable function of the ordered
pairwise observation.

Let $S_1,\ldots,S_m$ be the calibration scores and let $S_{m+1}$ be the score
of a future comparison.  Conditional exchangeability of the calibration pairs
and the future pair implies exchangeability of
$(S_1,\ldots,S_m,S_{m+1})$.  Let
\[
\widehat q_\alpha=S_{(\lceil (m+1)(1-\alpha)\rceil)}
\]
be the corresponding calibration order statistic, with the convention
$\widehat q_\alpha=+\infty$ if $\lceil (m+1)(1-\alpha)\rceil>m$.  The standard
split-conformal rank argument gives
\[
\bbP\{S_{m+1}\le \widehat q_\alpha\mid {\rm training}\}\ge 1-\alpha .
\]
Taking expectations over the training fold yields the unconditional marginal
coverage statement.  The argument is unchanged for extended-real scores,
provided ties and $+\infty$ values are ordered deterministically; if
$\widehat q_\alpha=+\infty$, the guarantee is valid but the resulting display
may be uninformative.

It remains to identify the event.  For any fixed $q$, let
$C_i(q)=\{r:d_i(r)\le q\}$.  By the definition of $S_\star$,
$S_\star(W,L)\le q$ holds exactly when the chosen local or globally extendable
compatibility event holds for $\calC(q)$.  Setting $q=\widehat q_\alpha$
therefore proves the displayed coverage claim.  The conclusion is about
future pairwise compatibility, not latent-rank coverage.
\end{proof}

\paragraph{Training-only randomized projection.}\phantomsection\addcontentsline{toc}{subsection}{Training-only randomized projection}
Fix $B\ge 1$ bootstrap replicates.  Define
$\mathcal F_B=\sigma(\calD_{\rm tr},U_B)$, where $U_B$ generates the
bootstrap resamples and is independent of calibration and future
observations conditional on the training fold $\calD_{\rm tr}$.
The selected radius $k_B$ and the projected table $d^{\rm proj}_{k_B}$
are $\mathcal F_B$-measurable.  Let $S_B$ be the local or global score
formed from this table, and let $\widehat q_{\alpha,B}$ be its conformal
quantile from calibration comparisons $Z_j=(W_j,L_j)$, $j=1,\ldots,m$.
Write $Z_{m+1}$ for the future comparison. Under the conditional exchangeability assumption
of Proposition~2,
\[
 \bbP\{S_B(Z_{m+1})\le\widehat q_{\alpha,B}\mid\mathcal F_B\}
 \ge 1-\alpha
 \quad\text{almost surely},
\]
and the same lower bound holds after averaging over training and
bootstrap randomness.

\begin{proof}
Conditional independence of $U_B$ implies that the joint conditional law
of $(Z_1,\ldots,Z_m,Z_{m+1})$ given $\mathcal F_B$ is the same as its law
given $\calD_{\rm tr}$, hence is invariant under permutations.  Conditional
on $\mathcal F_B$, applying the same fixed measurable map $S_B$ to each
observation preserves that invariance.  The calibration and future scores
are therefore exchangeable.  For the rank argument, append independent
continuous tie breakers to these $m+1$ scores.  The future score's ordered
rank is uniform on $\{1,\ldots,m+1\}$ conditional on $\mathcal F_B$.
For $\ell=\lceil(m+1)(1-\alpha)\rceil\le m$, rank at most $\ell$
implies that the future score is no larger than the $\ell$th calibration
score under the original weak inequality.  This event consequently has
probability at least $\ell/(m+1)\ge1-\alpha$; the tie breakers are needed
only for this argument.  If $\ell=m+1$, the threshold is $+\infty$ and the
probability is one.  Taking expectations proves the marginal statement.
Thus finite-$B$ variability or bias in $k_B$ changes the resulting sets,
while the coverage argument follows from the common training-fixed score
map and holds for each $B$ without a bootstrap asymptotic approximation.
\end{proof}

\paragraph{Reporting an ordering with abstention.}\phantomsection\addcontentsline{toc}{subsection}{Reporting an ordering with abstention}
For nonempty sets, report $i$ above $j$ only if $\max C_i<\min C_j$,
and report $j$ above $i$ only if $\max C_j<\min C_i$; otherwise abstain.
Let $D$ indicate a report on the next sampled pair and $F$ a report
contradicting its observed winner.  A display calibrated at level $\alpha$
with either score satisfies $\bbP(D=1,F=1)\le\alpha$.

\begin{proof}
For an observed winner $W$ and loser $L$, an incorrect report requires
$\max C_L<\min C_W$.  No ranks $r_W\in C_W$ and $r_L\in C_L$ can then
satisfy $r_W<r_L$.  Thus $\{D=1,F=1\}\subseteq\calE_{\rm loc}^{c}$.
For local calibration the result follows directly from Proposition~2.
For global calibration, use
$\calE_{\rm glob}\subseteq\calE_{\rm loc}$ before applying the same bound.
If $\bbP(D=1)>0$, the corresponding conditional error bound is only
$\min\{1,\alpha/\bbP(D=1)\}$.  The result concerns the next outcome,
not a latent order or a fixed pair selected after inspecting the display.
\end{proof}

\paragraph{Feasibility and pair-specific extension.}\phantomsection\addcontentsline{toc}{subsection}{Feasibility and pair-specific extension}
If $d_i(\widehat R_i)=0$ for a permutation $\widehat R$, then
$\widehat R\in\Pi(\calC(q))$ at every $q\ge0$, including after rank
dilation.  Hence GF is identically one for this anchored construction.
Pair-specific extension is stronger: with three items, the sets
$C_1=\{1,3\}, C_2=\{2\}, C_3=\{3\}$ contain the fitted permutation
$(1,2,3)$ and locally support $2\succ1$ through ranks $(2,3)$.
They cannot extend that relation to a permutation because item 3 occupies
rank 3.  This constructed example illustrates the distinction; it is not
an experimental gain for the spectral score.

\phantomsection\label{app:identity}
\paragraph{Destination tilting of a reversible kernel.}\phantomsection\addcontentsline{toc}{subsection}{Destination tilting of a reversible kernel}
Let $P$ be an irreducible stochastic matrix reversible with respect to a
positive stationary distribution $\pi$. For $v\in(0,\infty)^n$, define
$Q_{ab}=P_{ab}v_b/(Pv)_a$. Its stationary distribution is
\[
\pi^v_j=\frac{\pi_j v_j(Pv)_j}{\sum_a\pi_a v_a(Pv)_a}.
\]
For the destination tilt $v_j=\exp\{\lambda{\bf1}(j=i)\}$, this gives, for $j\ne i$,
\[
\frac{\pi_i^\lambda}{\pi_j^\lambda}
=\frac{\pi_i}{\pi_j}e^\lambda
\frac{1+P_{ii}(e^\lambda-1)}{1+P_{ji}(e^\lambda-1)},
\qquad
\left.\frac{d}{d\lambda}\log\frac{\pi_i^\lambda}{\pi_j^\lambda}\right|_{\lambda=0}
=1+P_{ii}-P_{ji}.
\]
The stationary-weighted divergence on this path satisfies
\[
D(Q^\lambda\Vert P)
=\lambda\pi_i^\lambda-\sum_a\pi_a^\lambda
\log\{1+P_{ai}(e^\lambda-1)\}
=\frac{\lambda^2}{2}\sum_a\pi_a P_{ai}(1-P_{ai})+o(\lambda^2).
\]
Thus identical stationary scores can yield different relative rank responses
and different intervention costs. These identities describe the population
control; an empirically fitted Rank Centrality kernel need not be reversible.

\begin{proof}
Write $Z=\sum_a\pi_a v_a(Pv)_a$. Detailed balance for $P$ implies
\[
\pi^v_a Q_{ab}
=Z^{-1}\pi_a v_aP_{ab}v_b
=Z^{-1}\pi_b v_bP_{ba}v_a
=\pi^v_b Q_{ba}.
\]
Hence $\pi^v$ is stationary for $Q$, which is irreducible because positive
$v$ preserves the support of $P$. Substituting the destination multiplier
gives the ratio formula; differentiating its logarithm at zero gives the
stated derivative. On the common positive support,
\[
\log(Q^\lambda_{ab}/P_{ab})
=\lambda{\bf1}(b=i)-\log\{1+P_{ai}(e^\lambda-1)\}.
\]
After averaging under $\pi^\lambda_a Q^\lambda_{ab}$, stationarity makes
the first term $\lambda\pi_i^\lambda$, giving the exact divergence formula.
For each row, its divergence has value and first derivative zero at the
origin, and second derivative $P_{ai}(1-P_{ai})$. Expanding the row
divergences and using $\pi^\lambda\to\pi$ establishes the quadratic term.
\end{proof}

\paragraph{Projection floor and zero-radius calibration.}\phantomsection\addcontentsline{toc}{subsection}{Projection floor and zero-radius calibration}
Suppose the nonnegative base costs satisfy $d_i(r)=0$ if and only if
$r=\widehat R_i$, where $\widehat R$ is a permutation of $1,\ldots,n$.
For $0\le k\le n-1$, define
$d_{i,k}(r)=\min_{|s-r|\le k}d_i(s)$ and
$C_{i,k}(q)=\{r:d_{i,k}(r)\le q\}$, with ranks restricted to $1,\ldots,n$.
Then, for every $q\ge0$,
\[
\frac1n\sum_i |C_{i,k}(q)|\ \ge\ 2k+1-\frac{k(k+1)}{n},
\]
with equality at $q=0$. For distinct items $W,L$, the local compatibility
score satisfies
\[
S_{{\rm loc},k}(W,L)=0
\quad\Longleftrightarrow\quad
\widehat R_W-\widehat R_L<2k.
\]
Let $j_\alpha=\lceil(m+1)(1-\alpha)\rceil$ and let $z_k$ count calibration
pairs satisfying this inequality. The conformal radius is zero if and only
if $z_k\ge j_\alpha$. These statements also hold after taking contiguous
hulls of the displayed sets.

\begin{proof}
Nonnegativity and the assumed zero sets give
\[
C_{i,k}(0)=\{\max(1,\widehat R_i-k),\ldots,
                 \min(n,\widehat R_i+k)\}.
\]
Every such band is contained in $C_{i,k}(q)$ for $q\ge0$.
Summing their lengths over the permutation $\widehat R$ gives
$n(2k+1)-k(k+1)$: truncation at each boundary removes
$1+\cdots+k=k(k+1)/2$ entries. This proves the size bound and equality.

The two bands support $W\succ L$ precisely when
$\max(1,\widehat R_W-k)<\min(n,\widehat R_L+k)$.
For $k=0$ this is $\widehat R_W<\widehat R_L$.
For $k\ge1$, the left endpoint is below $n$ and the right endpoint is above
1, so boundary truncation does not change whether
$\widehat R_W-k<\widehat R_L+k$. This proves the score equivalence.
Exactly $z_k$ of the nonnegative calibration scores are zero. Their
$j_\alpha$th order statistic is zero exactly when $z_k\ge j_\alpha$;
if $j_\alpha>m$, the radius is $+\infty$ and the inequality is impossible.
Finally, every zero-radius set is already an interval, and taking a hull
preserves these zero sets and only enlarges sets at positive radii.
\end{proof}

The count $z_k$ therefore permits exact early evaluation for a fixed local
score: when $z_k\ge j_\alpha$, the bands above are the full algorithm's
output, without evaluating positive-radius interventions. This evaluates
the prescribed conformal rule; it does not select a score or change $k$.
The numerical implementation requires the stated exact zero-set contract.
If a cost builder does not enforce it, the ordinary cost-table calculation
is used, without rounding near-zero costs. The global score requires its
own extension calculation and is not covered by this shortcut.

\phantomsection\label{app:adjacent}
\paragraph{Equivalence under adjacent-rank inclusion.}\phantomsection\addcontentsline{toc}{subsection}{Equivalence under adjacent-rank inclusion}
Suppose every set contains its fitted rank and all valid immediate neighbors. For a single observed pair, local and global compatibility then coincide, even for disconnected sets.
\begin{proof}
Label the items by fitted rank. A vote consistent with the fitted order is witnessed by that order. Otherwise let item $b$ beat item $a$, where $a<b$. From local witnesses $u\in C_b,v\in C_a$ with $u<v$, choose $x=\min(u,b-1)$ for $b$ and $y=\max(v,a+1)$ for $a$. Both choices belong to their sets, $x<y$, $x<b$ and $y>a$. Assign the remaining items in fitted order to the remaining positions in increasing order. For an item initially at $t$ and assigned to $s$, counting the deleted positions gives
\[
s-t=\mathbf1_{x<s}+\mathbf1_{y<s}-\mathbf1_{a<t}-\mathbf1_{b<t}.
\]
If $a<t<b$, this difference has absolute value at most one. If $t<a$, a displacement of two would require $s=t+2\le a+1\le y$ and $y<s$. If $t>b$, a displacement of minus two would require $s=t-2\ge b-1\ge x$ and $s<x$. Both are impossible. All remaining items therefore stay in their sets. The reverse implication follows by restriction of a permutation to the observed pair.
\end{proof}
For nonnegative costs anchored at zero at the fitted rank, projection with $k\ge1$ ensures the inclusion at every nonnegative threshold. Hence the two score functions, their calibration quantiles and their sets agree. For finite-precision costs the inclusion can instead be checked directly at a given threshold. This equivalence concerns one comparison, not a common permutation for several comparisons.

\phantomsection\label{app:cor1}
\paragraph{Corollary 1.}\phantomsection\addcontentsline{toc}{subsection}{Corollary 1}

\begin{proof}
Let $E_k$ be the failure event for the $k$th future comparison, namely
the event that the displayed rank sets constructed with radius
$\widehat q_{\alpha/K}$ do not satisfy the chosen compatibility event for that
future winner--loser relation.  Conditional on the training fold and fixed
design choices, each future comparison is exchangeable with the calibration
comparisons by assumption.  Proposition~2 applied at level $\alpha/K$ therefore
gives
\[
\bbP(E_k\mid{\rm training})\le \alpha/K
\]
for every $k=1,\ldots,K$.  The future comparisons need not be mutually
independent for the next step.  By the union bound,
\[
\bbP\left(\bigcup_{k=1}^K E_k\mid{\rm training}\right)
\le \sum_{k=1}^K \bbP(E_k\mid{\rm training})
\le \alpha .
\]
Taking expectations over the training fold proves that all $K$ pre-specified
future comparisons are compatible with probability at least $1-\alpha$.
\end{proof}

\paragraph{Finite-library selection bound.}\phantomsection\addcontentsline{toc}{subsection}{Finite-library selection bound}

\begin{proof}
Condition on the training and calibration folds, all auxiliary randomness used
to construct the candidate displays, and the finite library $\mathcal A$.  For
this concentration result, assume validation observations are conditionally
independent and identically distributed from the deployment law.  This is
stronger than the exchangeability assumption used for Proposition~2.  For
each $C\in\mathcal A$ and validation draw $t$, define
\[
Y_t(C)={\bf 1}\{\text{validation pair }t\text{ is compatible with }C\}.
\]
Let $Z_t(C)\in[0,1]$ denote the validation decisiveness contribution: in the
main experiments it is one when the displayed sets strictly separate the
validation winner and loser, and zero otherwise, including cases with an empty
displayed set.  Write
\[
\widehat c(C)=v^{-1}\sum_{t=1}^vY_t(C),\qquad
\widehat d(C)=v^{-1}\sum_{t=1}^vZ_t(C),
\]
and let $c(C)$ and $d(C)$ be the corresponding expectations under the
deployment pair distribution.

Hoeffding's inequality and a union bound over both statistics and all
candidates imply that, with probability at least $1-\delta$,
\[
\sup_{C\in\mathcal A}|\widehat c(C)-c(C)|\le \epsilon_c,\qquad
\sup_{C\in\mathcal A}|\widehat d(C)-d(C)|\le \epsilon_d,
\]
where
\[
\epsilon_c=\epsilon_d=\sqrt{\log(4|\mathcal A|/\delta)/(2v)}.
\]
We work on this event.

Suppose first that the empirical feasible set is nonempty.  The selected
display $\widehat C$ satisfies $\widehat c(\widehat C)\ge 1-\alpha_0$, and
therefore
\[
c(\widehat C)\ge \widehat c(\widehat C)-\epsilon_c
\ge 1-\alpha_0-\epsilon_c .
\]
Now take any robustly feasible candidate $C$ with
$c(C)\ge 1-\alpha_0+\epsilon_c$.  Then
$\widehat c(C)\ge 1-\alpha_0$, so $C$ is empirically feasible.  Since the
selection rule first minimizes the deterministic size criterion $s(C)$ over
the empirical feasible set,
\[
s(\widehat C)\le s(C).
\]
Taking the infimum over robustly feasible candidates gives the size oracle
inequality.

For the decisiveness comparison, assume that $\widehat C$ lies on the robust
minimum-size slice $s_\star$.  Let $C^\star$ be a robustly feasible candidate
with size $s_\star$.  The preceding argument shows that $C^\star$ is
empirically feasible, and the lexicographic rule compares $\widehat C$ and
$C^\star$ on the same size slice.  Since $-\widehat d$ is the second
lexicographic coordinate, the selected candidate satisfies
$\widehat d(\widehat C)\ge \widehat d(C^\star)$; the final $\alpha_C$ coordinate
is used only after ties in $\widehat d$.  Uniform concentration gives
\[
d(\widehat C)\ge \widehat d(\widehat C)-\epsilon_d
\ge \widehat d(C^\star)-\epsilon_d
\ge d(C^\star)-2\epsilon_d .
\]
Taking the supremum over robustly feasible candidates on the minimum-size slice
establishes the stated $2\epsilon_d$ bound.

If the empirical feasible set is empty, the fallback rule selects a candidate
maximizing $\widehat c(C)$.  For every $C\in\mathcal A$,
\[
c(C)\le \widehat c(C)+\epsilon_c
\le \widehat c(\widehat C)+\epsilon_c
\le c(\widehat C)+2\epsilon_c .
\]
Thus
$c(\widehat C)\ge \sup_{C\in\mathcal A}c(C)-2\epsilon_c$.  The same
concentration event also implies that empirical infeasibility rules out any
candidate with true compatibility at least $1-\alpha_0+\epsilon_c$.
\end{proof}

\paragraph{Auxiliary selection compatibility bounds.}\phantomsection\addcontentsline{toc}{subsection}{Auxiliary selection compatibility bounds}

\begin{proof}
The finite-library selection result also gives a direct bound for a
display chosen on a validation fold.  If the empirical threshold is set to
$\tau=1-\alpha_{\rm sel}+\epsilon_c$ and the empirical feasible set is nonempty,
then the selected display obeys $\widehat c(\widehat C)\ge\tau$, and uniform
concentration gives
\[
c(\widehat C)\ge \widehat c(\widehat C)-\epsilon_c
\ge 1-\alpha_{\rm sel}.
\]
This is a validation-sample, finite-library guarantee for the selected display;
it is distinct from the exact split-conformal guarantee for a candidate fixed
before validation.  The experiments use the nominal threshold $0.90$ and evaluate the selected display on untouched test pairs.

Under the same conditional i.i.d. validation assumption, the selection logic can be implemented with exact binomial lower
confidence bounds.  For a candidate $C$, let $X_C$ be the number of compatible
validation pairs among $v$ draws, and let $L_C$ be the one-sided
Clopper--Pearson lower confidence bound at level $\delta/|\mathcal A|$.  A
union bound gives
\[
\bbP\{\forall C\in\mathcal A:\ c(C)\ge L_C\}\ge 1-\delta .
\]
Therefore any validation-fold display with $L_C\ge 1-\alpha_{\rm sel}$
has the corresponding high-probability post-selection compatibility
bound.  This exact-binomial lower bound is less conservative than the
Hoeffding threshold in the real-data experiments.

For blocked validation data, replace pair indicators by block indicators.  Let
$B_g(C)=1$ if every validation comparison in block $g$ is compatible with
display $C$, and let $B_g(C)=0$ otherwise.  If validation blocks are
conditionally independent and identically distributed draws from the deployment block distribution, the same
Clopper--Pearson and union-bound argument gives a simultaneous lower bound on
the probability that a future block is completely compatible.  This lower bound
is used for prompts in Chatbot Arena, questions in MT-Bench, and respondents in
SUSHI; it is stricter than pair-level compatibility because one incompatible
comparison makes the entire block fail.
\end{proof}

\clearpage
\section{Intervention, Cost Construction, and Projection}\label{app:construction}

\paragraph{Destination-tilt path.}\phantomsection\addcontentsline{toc}{subsection}{Destination-tilt path}
Let $P_0$ be the row-stochastic ranking kernel fitted from the training
comparisons.  For an item $i$, the destination-tilt intervention changes the
probability of transitions into $i$ while preserving each row sum:
\[
Q^{(i,\lambda)}_{ab}
=
\frac{P_{0,ab}\exp\{\lambda{\bf 1}(b=i)\}}
{\sum_c P_{0,ac}\exp\{\lambda{\bf 1}(c=i)\}}.
\]
Positive values of $\lambda$ increase the incoming transition mass of item $i$,
and negative values decrease it.  The induced stationary distribution
$\pi(Q^{(i,\lambda)})$ gives a rank for item $i$ along this one-dimensional
path.  The path defines a graph-aware perturbation geometry: an item changes rank through the comparison graph encoded by the fitted Markov kernel.

\paragraph{Item--rank cost table.}\phantomsection\addcontentsline{toc}{subsection}{Item--rank cost table}
The ideal spectral cost for moving item $i$ to rank $r$ is
\[
d_i(r)
=
\inf_{\lambda:\ {\rm rank}_i(Q^{(i,\lambda)})=r}
\Delta(Q^{(i,\lambda)},P_0),
\]
where
\[
\Delta(Q,P_0)=
\left[
2\sum_a \pi_a(Q)\sum_b Q_{ab}\log\{Q_{ab}/P_{0,ab}\}
\right]^{1/2}.
\]
The radius is a Markov relative-entropy distance from the fitted kernel, with
the stationary distribution of the intervened chain weighting the rowwise
changes.  In the experiments, the infimum is replaced by a fixed grid search:
501 values of $\lambda$ on $[-7,7]$ are scanned before any calibration label is
scored.  If no grid point places item $i$ at rank $r$, the numerical table sets
$d_i(r)=+\infty$.  The conformal guarantee uses this finite, precomputed table and remains tied to the implemented score map.

\paragraph{Row-scaling construction.}\phantomsection\addcontentsline{toc}{subsection}{Row-scaling construction}
The row-scaling construction used in the bridge-query experiment is
\[
Q^{(i,\gamma)}_{ij}=\gamma P_{0,ij}\quad(j\ne i),\qquad
Q^{(i,\gamma)}_{ii}=1-\gamma\sum_{j\ne i}P_{0,ij}.
\]
The grid ranges from $\gamma_{\min}$ to the largest feasible value that keeps the diagonal nonnegative, with $\gamma=1$ included.  The cost is $|\log\gamma|$.  This intervention is local to the source row of item $i$: it changes how strongly the fitted Markov chain lets the walk leave item $i$ while preserving the relative outgoing destinations learned from the comparison graph.  Because row scaling has a simpler interpretation than destination tilting, we treat it as an auxiliary geometry rather than the primary spectral construction.

\paragraph{Reachability and projection.}\phantomsection\addcontentsline{toc}{subsection}{Reachability and projection}
Because the destination-tilt path is one-dimensional, it can skip ranks when
stationary probabilities cross in groups or remain nearly tied.  This produces
incomplete reachability: some item--rank pairs have infinite cost even though a
larger perturbation family might realize them.  The projected display uses a
rank-neighborhood closure
\[
d^{\rm proj}_{i,k}(r)=\min_{|s-r|\le k}d_i(s).
\]
Projection therefore fills ranks that are close to ranks reached by the
spectral path.  It is a display regularizer applied before calibration.  Increasing $k$ usually improves reachability and
stability at the cost of larger displayed rank sets.  The fixed real-data
spectral projection uses $k=1$; the synthetic
stability row chooses $k$ by a training-only bootstrap rule with 25 resamples,
item target 0.90, and bootstrap quantile 0.90.

\paragraph{Calibration safety.}\phantomsection\addcontentsline{toc}{subsection}{Calibration safety}
All intervention grids, numerical tolerances, projection rules, and
training-only bootstrap choices are fixed before calibration labels are
converted into scores.  Conditional on the training fold and these design
choices, spectral, projected spectral, score-gap, and rank-radius displays are
all just deterministic item--rank cost tables.  The conformal proof in
Proposition~2 therefore applies to any one such table fixed before calibration.
A separate finite-library bound applies when validation later chooses from a
finite set of tables and nominal levels.

\phantomsection\label{app:complexity}
\paragraph{Computational complexity.}\phantomsection\addcontentsline{toc}{subsection}{Computational complexity}
Let $n$ be the number of items, $G$ the number of tilt values per item,
$m_{\rm tr}$ the training sample size, and $I$ the largest number of power
iterations used for a stationary distribution.  The bounds below describe
the dense reference implementation.  In particular, $I$ is retained in the
bounds: slowly mixing kernels can require more iterations.

Fitting the training kernel and its stationary ranking costs
$O(m_{\rm tr}+(I+1)n^2+n\log n)$.  Constructing the destination-tilt table
requires $nG$ stationary solves.  Each solve costs $O(In^2)$, and forming
the tilted matrix, evaluating its relative entropy, and sorting its
stationary probabilities cost $O(n^2+n\log n)$.  The total is therefore
$O(G(I+1)n^3)$.  Interventions are processed sequentially, so the table and
working matrices occupy $O(n^2)$ space.  This construction is performed
once per training fit, not once per calibration comparison.  Applying the
rank-neighborhood projection costs $O(n^2\min\{n,2k+1\})$.

Once this table is available, the local score uses a prefix-minimum scan
over the loser's candidate ranks.  It takes $O(n)$ time per comparison,
or $O(hn)$ for $h$ comparisons, and constant additional working space.
The global score checks full-permutation feasibility by bipartite
matching.  Write $M\le n^2$ for the number of distinct finite costs.  At
each candidate radius, the implementation enumerates at most
$n(n-1)/2$ ordered winner--loser rank assignments.  Each assignment fixes
two rows and columns, then runs a depth-first augmenting-path matching
test.  An augmentation visits at most $n$ ranks and scans at most $n$
entries per visit; at most $n$ augmentations are needed.  Thus each
matching test costs $O(n^3)$ and each radius test costs $O(n^5)$.
Binary search over the finite costs gives the conservative per-comparison
bound
\[
 O\!\left(n^2\log n+n^5\log(M+1)\right).
\]
The first term accounts for sorting the distinct thresholds, which the
reference implementation repeats for each comparison.  The working
space is $O(n^2)$; storing $h$ scores adds $O(h)$ for either method.
Successful early matchings often make the observed running time much
smaller than this worst-case bound.  The implementation uses matching,
not an integer linear program.

For $B$ training bootstrap replicates, let $I_B$ bound the iterations in
each bootstrap fit.  Resampling, refitting, and sorting cost
$O(B[m_{\rm tr}+(I_B+1)n^2+n\log n])$.  Computing the displacement
quantiles and selecting $k$ adds at most $O(nB\log B+n^2)$.
The bootstrap needs $O(Bn+n^2+m_{\rm tr})$ working space.  It refits the
training ranking, not the $nG$ interventions: the spectral table is
constructed only once and projected after $k$ is selected.

\clearpage
\section{Experiment Details}\label{app:experiments}

\paragraph{Matched population coverage with the original spectral path.}\phantomsection\addcontentsline{toc}{subsection}{Matched population coverage with the original spectral path}
Training pairs are uniform on the edges of a six-item clique with six additional items attached to two clique members each. We crossed training sizes 1,200 and 4,800 with three strength layouts and Bradley--Terry strength spans 0.75 and 1.5, within each of 20 independent seed blocks. All three costs use common one-rank enlargement, without taking a contiguous hull. The spectral path has 501 grid points. For each training fit we evaluate compatibility using the known matchup and outcome probabilities. Mixing the two adjacent displays bracketing 90\% coverage gives the linearly interpolated span; the mixture is for evaluation only. Inclusive span counts internal gaps. In only one of 240 spectral fits did cardinality differ from span at the matched point.
\begin{center}
\begin{tabular}{lrrr}\toprule
Future matchup law & Spectral & Score-gap & Rank-radius\\\midrule
Inverse training-degree product & 4.445 & 4.850 & 4.955\\
Training-degree product & 5.645 & 4.856 & 4.975\\
Uniform on all pairs & 5.066 & 4.943 & 5.044\\
Uniform on training edges & 5.652 & 4.995 & 5.132\\\bottomrule
\end{tabular}
\end{center}
For the inverse-degree law the paired 95\% intervals for the spectral span minus the two baselines are respectively $[-0.452,-0.359]$ and $[-0.548,-0.472]$; under degree weighting they are $[0.740,0.839]$ and $[0.598,0.743]$. Each interval uses the 20 paired seed-block means.

\phantomsection\label{app:training}
\paragraph{Training information and outcome noise.}\phantomsection\addcontentsline{toc}{subsection}{Training information and outcome noise}
We fix the generating strengths and matchup frequencies in dense ten-item Bradley--Terry data and in a twelve-model Arena design derived solely from one training split. The Arena ranks are known by construction, not treated as the true ranks of the live leaderboard. At temperatures 0.5, 1 and 2, the log odds of each outcome are the fixed strength difference divided by temperature. Each of 30 seed blocks supplies nested training samples of 300, 1,200, 4,800 and 19,200 comparisons, and independent calibration and test samples of sizes 2,000 and 10,000. We vary training size at fixed noise and separately vary noise with the population kernel supplied. Individual true-rank coverage averages membership over items, not simultaneous coverage over a leaderboard.

At temperature one, increasing training size from 300 to 19,200 raises semi-synthetic Arena true-rank coverage from 81.7\% to 100\% at fixed $k=1$; mean span changes from 6.06 to 5.82. With training-bootstrap enlargement ($B=25$), coverage rises from 91.1\% to 99.7\% while mean span falls from 8.13 to 5.41 (paired reduction $2.72$, 95\% interval $[2.25,3.19]$). At fixed $k=1$ the interval for span reduction includes zero. With the population kernel supplied, raising temperature from 0.5 to 2 instead increases mean Arena span from 4.06 to 6.60 at $k=1$. The remaining width reflects differences in outcome noise even in the absence of rank-estimation error.
\begin{figure}[htbp]\centering
\includegraphics[width=.82\linewidth]{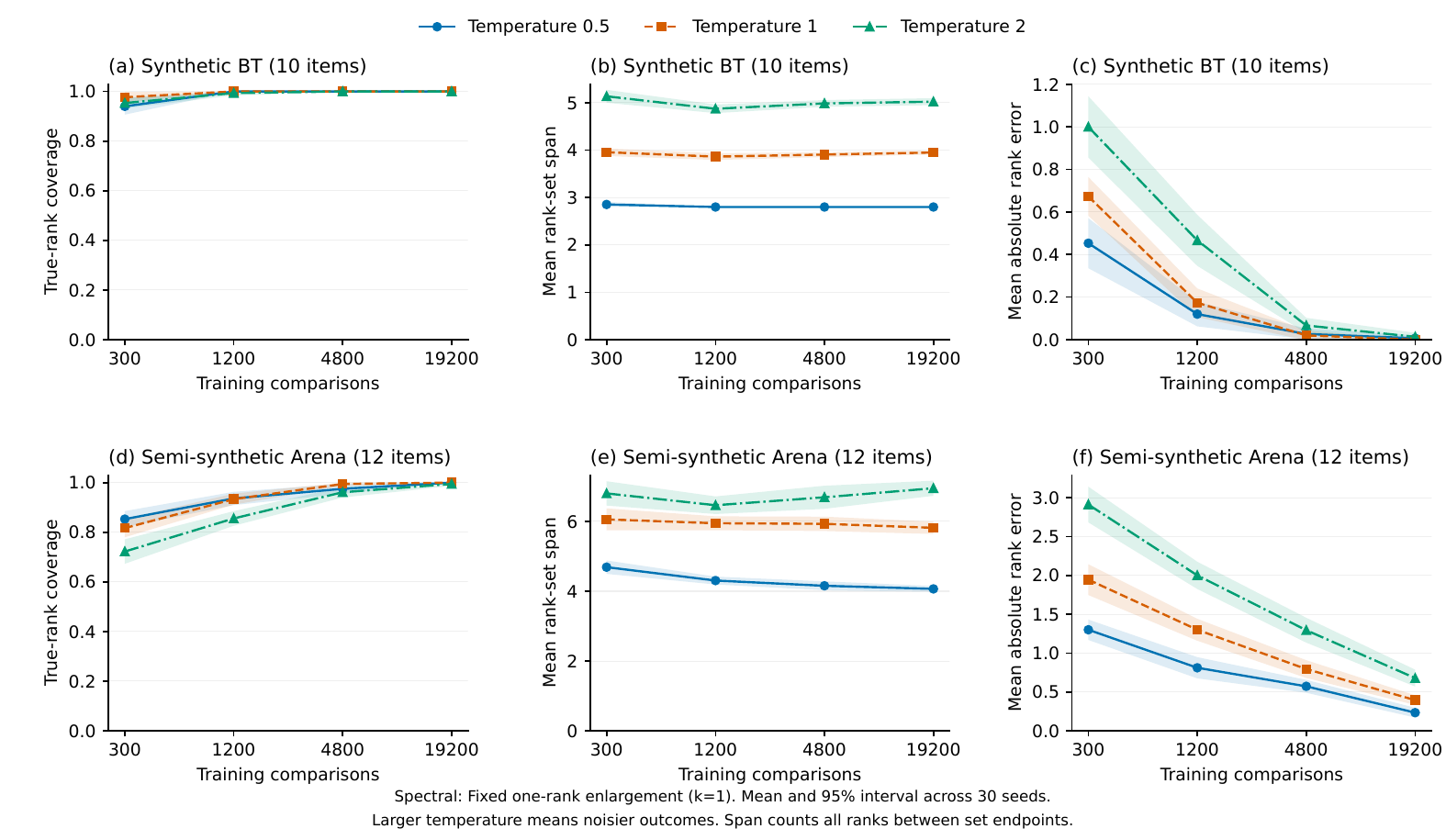}
\caption{Training-size sweeps at fixed one-rank enlargement. Individual true-rank coverage, inclusive span and fitted-rank error describe different properties of the same displays.}
\end{figure}
\begin{figure}[htbp]\centering
\includegraphics[width=.82\linewidth]{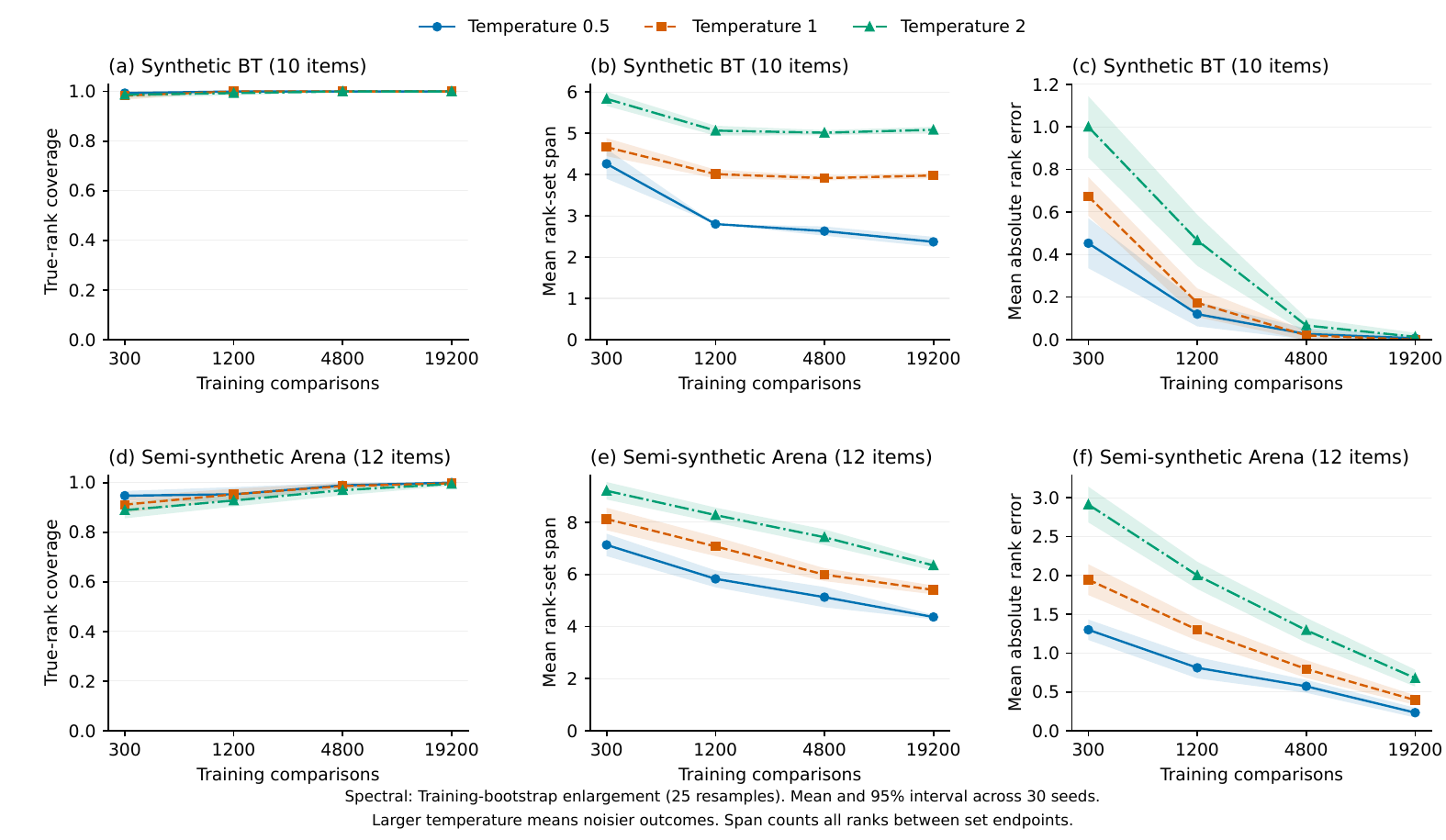}
\caption{The same training-size sweeps with enlargement chosen by training bootstrap.}
\end{figure}

\paragraph{A diagnostic before calibration.}\phantomsection\addcontentsline{toc}{subsection}{A diagnostic before calibration}
Using training outcome frequencies, interpolate the score-gap coverage--size curve at 90\% coverage. At that mean size compare the training weight of outcomes supported by each cost, interpolating adjacent displays. The sign predicts which cost gives smaller sets at matched coverage. In the separate diagnostic experiment (8,001 path points, contiguous sets, common $k=0$), predictions were fixed before external evaluation. On independent simulations the sign was correct in 480 of 559 evaluable cases (85.9\%; 17 prediction ties). It favored score-gap in 11 of 12 MT-Bench splits and was correct on test in 7 of 12, versus 8 of 12 for always choosing score-gap. These are efficiency diagnostics, not guarantees or test-selected costs for the main benchmark.

\paragraph{Full-size construction and direct global evaluation.}\phantomsection\addcontentsline{toc}{subsection}{Full-size construction and direct global evaluation}
SUSHI in the main comparison is the ten-item release: building its $10\times10$ table takes 1.12 s on average. A separate SUSHI-100 timing run takes 38.98 s on one BLAS thread; it does not supply a fourth predictive benchmark.
On the same single-seed simulated inputs within each size (501 tilts per item; Intel i7-13620H), four workers with adjacent-tilt warm starts take 20.7 s versus 37.1 s serially at 100 items, and 72.0 s versus 285.0 s at 200. Sampled total memory for the accelerated builds is 208 and 216 MiB respectively. These are distinct from the three-seed benchmarks below. With 12 items, 501 tilts and $k=1$, observed global coverage ranges from 90.55\% to 90.93\% over uniform pairs, training edges, and degree- or inverse-degree-weighted pairs. Calibration of 1,000 comparisons takes 0.064 s on average after table construction.

\paragraph{Benchmark splits.}\phantomsection\addcontentsline{toc}{subsection}{Benchmark splits}
The synthetic experiments use Bradley--Terry data.  Each repetition draws latent abilities, simulates training, calibration, and test pairs, fits Rank Centrality on the training pairs, calibrates on held-out pairs, and evaluates pairwise compatibility on test pairs.  The dense experiments use $n=10$ and $n=20$ item settings; the sparse experiment uses $n=20$ on a connected random comparison graph.

The main real-data table in the paper is fixed-nominal.  Training comparisons fit the Rank Centrality kernel, calibration comparisons compute the conformal radius at the pre-specified level $\alpha=0.10$, and final test pairs report coverage and display summaries.  The validation fold is unused for the main fixed-nominal table.  Separate supplementary tables use the same four-way split to study validation-based operating-point choice; those tables are explicitly governed by the finite-library statements above.  For SUSHI, respondents are split into training, calibration, validation, and test groups; training rankings are converted into all implied pairwise comparisons, while calibration, validation, and test each use one random pair per respondent.  The full-data Borda ranking is used only as a descriptive reference.

The AI-facing experiments use MT-Bench human judgments and the public Chatbot Arena human-preference data.  MT-Bench is split at the winner--loser judgment level.  Chatbot Arena contains model A wins, model B wins, and ties; we discard ties, retain the 12 most frequent models among non-tie battles, and split the remaining battles into 5000 training, 2000 calibration, 1000 validation, and 1000 test comparisons.  These public-data runs evaluate the sampled comparison stream.  A deployment with repeated prompts, users, or traffic sources should block at that level before applying the same conformal calibration and any family-level display choice.  The full top-12 Rank Centrality ordering is only a descriptive reference.

When a deployment has repeated prompts, users, or traffic sources, the same
pipeline can be run with block indicators rather than individual pair labels in
validation-based operating-point choice.  The block-level calculation in this supplement uses public
prompt identifiers for Chatbot Arena, question identifiers for MT-Bench, and
respondents for SUSHI.  Section~6 discusses recalibration when the comparison stream changes.

\phantomsection\label{app:validation}
\paragraph{Full-library slack selection.}\phantomsection\addcontentsline{toc}{subsection}{Full-library slack selection}
For validation-selected operating points, we also export the full
method-by-nominal candidate grid and apply the validation selector directly to
all 39 candidates.  The nominal threshold $\tau=0.90$ gives test
compatibilities 0.922, 0.908, and 0.904 on Arena, MT-Bench, and SUSHI.  The
stricter $\tau=0.95$ selector gives 0.970, 0.956, and 0.954, with average widths
6.87, 3.15, and 6.01.  With $\delta=0.05$, the Hoeffding slacks
$\epsilon_c$ are 0.063, 0.107, and 0.073, so a formal 0.90 post-selection
guarantee requires thresholds 0.963, 1.007, and 0.973.  At these formal
thresholds, Arena with $\tau=0.964$ has test compatibility 0.980 and width 7.32,
while SUSHI with $\tau=0.974$ has test compatibility 0.989 and width 7.00.
For MT-Bench, the Hoeffding finite-library slack exceeds the available validation margin because the validation split is small.  The Bonferroni pair-level
exact-binomial LCB selector passes all splits at target 0.90, with mean lower
bounds 0.915, 0.916, and 0.919; its test compatibilities are 0.944, 0.956, and
0.945 with widths 6.06, 3.14, and 5.73.

\phantomsection\label{app:blocks}
\paragraph{Block-complete lower bounds.}\phantomsection\addcontentsline{toc}{subsection}{Block-complete lower bounds}
The block-level calculation reruns the finite-library selector with block
indicators.  For the small-block setting, the nominal grid is predeclared as
$\alpha_C\in\{0.02,0.04,0.06,0.08,0.10\}$ for each of the three display
families.  On Chatbot Arena, prompt blocks are almost one comparison each after
filtering, and the block-complete LCB selector passes all twelve splits:
mean block-complete lower bound 0.917, test block-complete compatibility 0.944,
and average width 6.03.  On SUSHI, respondent blocks also pass all twelve
splits: mean lower bound 0.923, test block-complete compatibility 0.949, and
average width 5.73.  MT-Bench has about 80 question blocks.  The same calculation has mean lower bound 0.889, passes six of twelve splits, and gives untouched test block-complete compatibility 0.967 with average width 4.43.  The MT-Bench block calculation is therefore limited by the small number of question blocks.

\paragraph{Additional comparison summaries.}\phantomsection\addcontentsline{toc}{subsection}{Additional comparison summaries}
The remaining tables read the same calibrated displays from three angles.  The
graph-regime summary reports the smallest display at the 0.90 threshold across
block-bridge probes.  Row scaling is narrowest in 10 of 12 bridge-query cells,
whereas all-pair queries split across spectral, score-gap, and rank-radius
families.  The objective summary recomputes winners under five utilities that
combine size, weighted decisiveness, and top-three resolution: spectral
projection wins all five on Chatbot Arena, score-gap wins all five on MT-Bench,
and SUSHI is split.  The exchangeability table records the block unit, block
count, block-complete LCB, and untouched test block-complete compatibility for
each real dataset.  These tables characterize which rank-set geometry is most
efficient in each query regime.
\paragraph{Attribution ablation.}\phantomsection\addcontentsline{toc}{subsection}{Attribution ablation}
Table~\ref{tab:real-ablation} separates the destination-tilt cost, rank
projection, and projection applied to the score-gap and rank-radius baselines.
This is a separate ablation over the same three real-data sources.  It uses the same training, calibration, validation, and test roles as the supplementary operating-point analyses, so it should be read as an attribution study rather than as a duplicate of the main fixed-nominal table.  The ablation clarifies the role of the projection step.  On Chatbot Arena, projecting score-gap also improves
width and decisiveness, so projection explains part of the gain.  On MT-Bench
and SUSHI, raw destination tilt is sharper than the projected spectral row.
These results support a component-level reading of the method: the spectral path
and the projection regularizer are distinct ingredients.

\begin{table}[htbp]
\centering
\scriptsize
\setlength{\tabcolsep}{3pt}
\begin{tabular}{llrrr}
\toprule
Data & Method & Cov. & Size & W-Dec.\\
\midrule
Arena & Dest. tilt & .922 & 6.43 & .24\\
Arena & Spectral proj. & .913 & 5.96 & .25\\
Arena & Dest. proj. $k=2$ & .912 & 5.47 & .21\\
Arena & Score-gap & .923 & 7.03 & .23\\
Arena & Score-gap proj. & .913 & 5.70 & .26\\
Arena & Rank-radius & .946 & 6.00 & .15\\
\midrule
MT-Bench & Dest. tilt & .911 & 2.57 & .54\\
MT-Bench & Spectral proj. & .915 & 2.69 & .40\\
MT-Bench & Dest. proj. $k=2$ & .986 & 4.00 & .07\\
MT-Bench & Score-gap & .916 & 2.56 & .59\\
MT-Bench & Score-gap proj. & .920 & 2.72 & .40\\
MT-Bench & Rank-radius & .926 & 2.89 & .36\\
\midrule
SUSHI & Dest. tilt & .909 & 4.93 & .35\\
SUSHI & Spectral proj. & .908 & 5.17 & .27\\
SUSHI & Dest. proj. $k=2$ & .907 & 5.06 & .27\\
SUSHI & Score-gap & .907 & 5.27 & .37\\
SUSHI & Score-gap proj. & .902 & 5.10 & .28\\
SUSHI & Rank-radius & .952 & 5.80 & .13\\
\bottomrule
\end{tabular}
\caption{Real-data attribution ablation at target 0.90.  Cov. is untouched
test pair compatibility, Size is average displayed set size, and W-Dec. is
test-weighted pairwise decisiveness.  Values are means over twelve splits.}
\label{tab:real-ablation}
\end{table}

\begin{figure}[htbp]
\centering
\includegraphics[width=.78\linewidth]{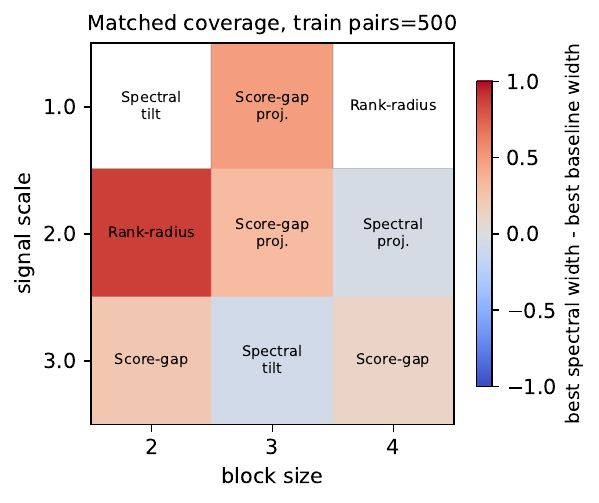}
\caption{Empirical graph-regime experiment.  Labels show the winning method in
each cell; color is best spectral width minus best non-spectral baseline width.}
\label{fig:graph-regime-grid}
\end{figure}

\paragraph{Graph-regime experiment.}\phantomsection\addcontentsline{toc}{subsection}{Graph-regime experiment}
Figure~\ref{fig:graph-regime-grid} gives a small empirical regime grid
for block-bridge comparison graphs.  Items are arranged in local comparison
blocks joined by bridge edges; the test distribution samples all item pairs.
Calibration samples graph edges, whereas evaluation samples all item pairs.
This is a distribution-shift stress test outside Proposition~2.
Evaluation-based operating-point selection in this historical grid is
descriptive, not a deployment procedure.
Each cell reports the method with the smallest average size among methods whose
empirical compatibility on the evaluation split is at least 0.90.  Color shows the width of the
best spectral method minus the width of the best non-spectral baseline, so blue
cells favor the spectral family.  The grid deliberately includes projected
score-gap as a baseline.  Spectral methods win three of nine cells in this
light grid, score-gap or projected score-gap win four, and rank-radius wins two.
The advantage therefore depends on the query distribution.

\begin{figure}[htbp]
\centering
\includegraphics[width=.72\linewidth]{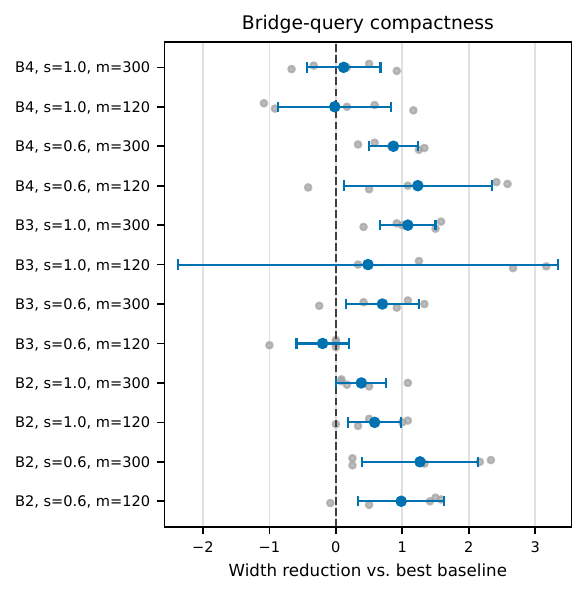}
\caption{Bridge-query empirical experiment.  Each row is a
block-bridge regime, with $B$ denoting block size, $s$ the Bradley--Terry signal
scale, and $m$ the number of training comparisons.  The horizontal axis is the
average-width reduction of the best row-scaling display relative to the best non-spectral baseline at the 0.90 empirical compatibility threshold; positive values favor row-scaling costs.  Grey points are paired seed-level differences and
blue points show mean $\pm$ 95\% CI over five seeds.}
\label{fig:row-spectral-bridge}
\end{figure}

\phantomsection\label{app:bridge}
\paragraph{Bridge-query experiment.}\phantomsection\addcontentsline{toc}{subsection}{Bridge-query experiment}
Figure~\ref{fig:row-spectral-bridge} reports an auxiliary row-scaling comparison.  Calibration samples all training-graph edges and evaluation samples bridge edges only, so this historical experiment also lies outside the exchangeability assumption of Proposition~2.  Each cell compares row-scaling costs, rank-projected row-scaling costs, score-gap costs with the same rank projections, and rank-radius.  The selected display is the smallest mean-width candidate whose empirical compatibility on the evaluation split is at least 0.90.  These evaluation-selected results are descriptive: row scaling is narrowest in 10 of 12 cells.  In the four block-two cells, its compatibility is 0.904--0.925 and its average size is 0.38--1.27 ranks smaller than the best non-spectral baseline.  Row scaling has a different cost from destination tilting; these results do not establish an advantage of the main destination-tilt construction.

\paragraph{Common-projection comparisons.}\phantomsection\addcontentsline{toc}{subsection}{Common-projection comparisons}

The common-projection experiment uses twelve shared splits of each real dataset, seed 20260714, and the 501-point destination grid on $[-7,7]$. Every family uses the same fixed projection radius, either $k=0$ or $k=1$. The train/calibration/validation/test sizes are 2500/1000/750/750 respondents for SUSHI, 1200/600/350/350 comparisons for MT-Bench, and 5000/2000/1000/1000 for Arena. SUSHI contains ten items. Intervals below use paired split differences and describe splitting variability conditional on these datasets; they are unadjusted for multiple comparisons.

\begin{table}[htbp]
\centering\small
\begin{tabular}{llrrrrl}
\toprule
Data & $k$ & Cov. D & Cov. S & Size D & Size S & D--S size [95\% CI]\\
\midrule
SUSHI & 0 & 0.907 & 0.906 & 4.88 & 5.30 & -0.417 [-0.676, -0.157]\\
SUSHI & 1 & 0.906 & 0.908 & 5.09 & 5.20 & -0.108 [-0.177, -0.039]\\
MT-Bench & 0 & 0.916 & 0.915 & 2.68 & 2.58 & +0.097 [-0.074, +0.269]\\
MT-Bench & 1 & 0.916 & 0.920 & 2.71 & 2.75 & -0.042 [-0.090, +0.006]\\
Arena & 0 & 0.909 & 0.907 & 5.99 & 6.46 & -0.465 [-0.746, -0.185]\\
Arena & 1 & 0.913 & 0.917 & 5.94 & 5.76 & +0.174 [+0.069, +0.278]\\
\bottomrule
\end{tabular}
\caption{Common-projection comparison at fixed $\alpha=0.10$. D: destination tilt; S: score-gap. All means use twelve splits; brackets give paired Student-$t$ 95\% intervals for D minus S in average cardinality. Different achieved coverages are shown explicitly.}
\label{tab:common-fixed}
\end{table}

Without projection, destination costs yield smaller sets on SUSHI and Arena at similar observed coverage. With the same $k=1$ projection, the mean reduction on SUSHI is smaller, Arena favors score-gap, and MT-Bench's paired size interval includes zero. Projection thus changes the comparison between cost geometries.

\paragraph{Ordering decisions with abstention.}\phantomsection\addcontentsline{toc}{subsection}{Ordering decisions with abstention}

At fixed $\alpha=0.10$ and $k=1$, destination displays report a direction on mean fractions 0.278, 0.399, and 0.261 of test comparisons on SUSHI, MT-Bench, and Arena. The corresponding fractions of all comparisons receiving a report contradicted by the observed winner are 0.0628, 0.0324, and 0.0583. These joint error frequencies quantify the consequence of the compatibility guarantee; they are not error frequencies conditional on reporting.

\paragraph{Validation-selected operating points.}\phantomsection\addcontentsline{toc}{subsection}{Validation-selected operating points}

For each cost family and fixed projection, calibration constructs candidates at levels $0.02,0.04,0.05,0.06,0.08,0.10,0.12,0.14,0.16,0.18,0.20,0.25,0.30$. Validation chooses the smallest display with compatibility at least the desired target, breaking ties by greater validation weighted decisiveness and then smaller nominal level. If no candidate qualifies, it selects maximum validation coverage and records the failed target. Selections are saved before test evaluation. Targets 0.90, 0.925, and 0.95 and every candidate are retained in the results; the table shows 0.90. This empirical selection criterion does not impose equal test coverage or inherit a fixed-level conformal guarantee.

\begin{table}[htbp]
\centering\small
\begin{tabular}{llrrrrl}
\toprule
Data & $k$ & Cov. D & Cov. S & Size D & Size S & D--S size [95\% CI]\\
\midrule
SUSHI & 0 & 0.909 & 0.907 & 4.93 & 5.27 & -0.333 [-0.607, -0.059]\\
SUSHI & 1 & 0.908 & 0.902 & 5.17 & 5.10 & +0.075 [-0.071, +0.221]\\
MT-Bench & 0 & 0.911 & 0.916 & 2.57 & 2.56 & +0.014 [-0.169, +0.197]\\
MT-Bench & 1 & 0.915 & 0.920 & 2.69 & 2.72 & -0.028 [-0.069, +0.013]\\
Arena & 0 & 0.922 & 0.923 & 6.43 & 7.03 & -0.597 [-0.973, -0.222]\\
Arena & 1 & 0.913 & 0.913 & 5.96 & 5.70 & +0.257 [+0.117, +0.397]\\
\bottomrule
\end{tabular}
\caption{Untouched test performance after targeting 0.90 on validation. D and S have the same projection. Brackets are paired Student-$t$ 95\% intervals across twelve splits. Coverage is measured, not set to 0.90.}
\label{tab:common-validation}
\end{table}

\begin{figure}[htbp]\centering

\includegraphics[width=\linewidth]{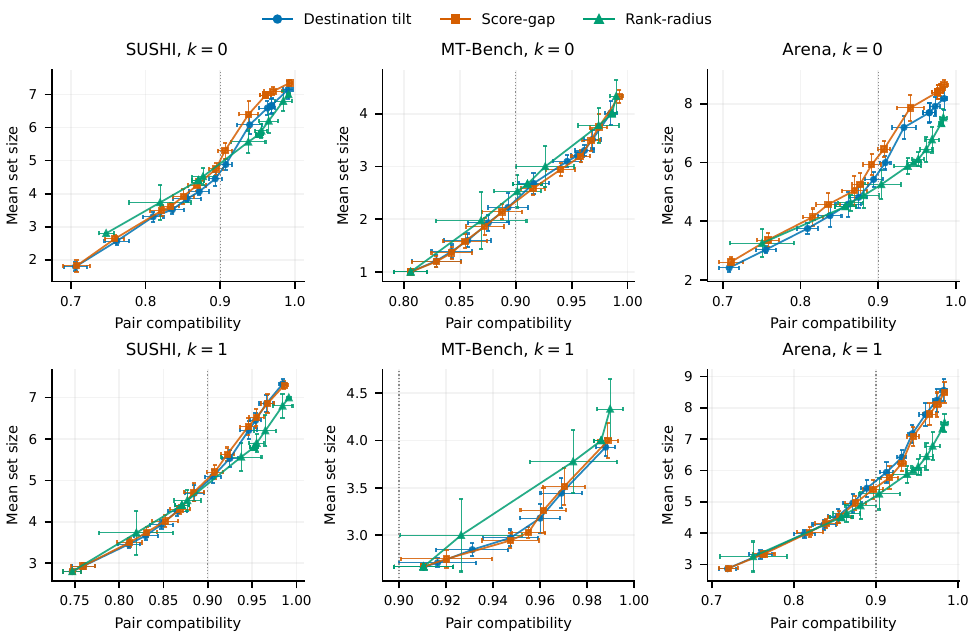}

\caption{Coverage--size curves for the three cost families with a common projection, across the thirteen prespecified nominal levels. Error bars are Student-$t$ 95\% intervals for the split mean, conditional on the observed dataset, across twelve splits. Test curves are descriptive; they do not determine the validation-selected display.}\label{fig:common-curves}\end{figure}

\paragraph{Query-matched graph comparisons.}\phantomsection\addcontentsline{toc}{subsection}{Query-matched graph comparisons}

The new graph experiment uses twelve items in blocks of three or four, 2000 training comparisons, and twelve independent seeds. For each fitted graph, calibration (1000), validation (1000), and test (3000) comparisons are independent samples from the same bridge-only or within-block law. All six family/projection combinations share these samples. The fixed 501-point destination grid is evaluated by a batched stationary linear solve, with residual and power-iteration agreement checks. Bridge-only coverage is 1.00 for every method at nominal 0.90 in these runs, consistent with conservatism from the discrete score distribution. For $k=1$, destination versus projected score-gap sizes are 3.479 versus 3.389 (blocks of three) and 3.076 versus 3.049 (blocks of four). These regimes provide no evidence of a destination advantage over the equally projected baseline. For raw destination costs and within-block queries in blocks of four, local calibration gives local/global compatibility 0.9102/0.9045; calibrating the global score gives 0.9102/0.9102 with size increasing from 3.979 to 4.007. Thus pair-specific extension can bind, although its observed effect is small.

\paragraph{Computation at larger item counts.}\phantomsection\addcontentsline{toc}{subsection}{Computation at larger item counts}

We measured dense BT workloads with $n=10,20,50,100$, three seeds per size, and $\max\{700,10\binom n2\}$ training comparisons. Each destination table evaluates all 501 tilts for every item using the original power-iteration arithmetic, tolerance $10^{-13}$, and cap 100000. Timings include solver diagnostics and exclude data generation, interpreter startup, and serialization. The CPU run uses single-thread BLAS, Python 3.11.5, NumPy 1.26.4, Windows, and an Intel i7-13620H processor with 32 GB RAM. Local and global timings evaluate the same 128 test comparisons, not all possible ordered pairs. Peak RSS is sampled every approximately 20 ms and includes the Python process; it is a lower bound on the exact peak.

\begin{table}[htbp]\centering\small
\begin{tabular}{rrrrrr}
\toprule
$n$ & Destination (s) & Score-gap (s) & Local (s) & Global (s) & Peak RSS (MiB)\\
\midrule
10 & 1.467 (0.253) & 0.001 (0.000) & 0.003 (0.001) & 0.066 (0.016) & 41.1\\
20 & 3.452 (0.358) & 0.001 (0.000) & 0.004 (0.002) & 0.197 (0.041) & 41.1\\
50 & 12.968 (0.101) & 0.001 (0.000) & 0.005 (0.001) & 1.322 (0.217) & 41.3\\
100 & 44.619 (2.574) & 0.006 (0.003) & 0.012 (0.009) & 6.448 (0.624) & 43.8\\
\bottomrule\end{tabular}
\caption{Measured mean CPU wall times with seed standard deviations, three seeds per size. Local/global stages use destination costs with $k=1$. All reported stages completed. Peak RSS is the maximum sampled resident memory across these stages and seeds.}\label{tab:scaling}\end{table}

No completed destination solve exhausted the iteration cap; the maximum recorded stationary residual was below $10^{-13}$. Auxiliary row-scaling runs exceeded their 15-second stage cap at $n=50$ and $n=100$ and are recorded as censored rather than timed completions. These computational measurements do not establish ranking accuracy or coverage for larger real leaderboards. A separate one-seed run on the cached ten-item SUSHI data took 1.191 seconds for the destination table, with 2500 training respondents; this is not a three-seed estimate.

\paragraph{Retrospective equal-coverage comparison.}\phantomsection\addcontentsline{toc}{subsection}{Retrospective equal-coverage comparison}

To separate size from realized coverage, we interpolate between adjacent prespecified operating points on each aggregate test coverage--size curve at targets 0.90, 0.925, and 0.95. The interpolation represents a randomized mixture of the two neighboring displays, not a new deterministic display. We use no lower envelope, extrapolation, or test-based selection of the deployed procedure. For each of 2000 paired bootstrap resamples of the twelve split indices, we reconstruct both curves and their interpolated size difference. Targets outside observed support remain unavailable. Intervals are percentile intervals conditional on bootstrap support, with that support fraction reported; they describe split variability for these datasets. This retrospective comparison does not inherit a conformal guarantee. Table~\ref{tab:retrospective} retains all destination--score-gap targets and both projection choices.

\begin{table}[htbp]\centering\small
\begin{tabular}{llrrlr}
\toprule
Data & $k$ & Target & D--S size & Paired 95\% interval & Bootstrap support\\
\midrule
SUSHI & 0 & 0.900 & -0.355 & [-0.581, -0.157] & 1.000\\
SUSHI & 0 & 0.925 & -0.407 & [-0.697, -0.039] & 1.000\\
SUSHI & 0 & 0.950 & -0.395 & [-0.712, -0.156] & 1.000\\
SUSHI & 1 & 0.900 & -0.056 & [-0.109, +0.001] & 1.000\\
SUSHI & 1 & 0.925 & -0.179 & [-0.257, -0.075] & 1.000\\
SUSHI & 1 & 0.950 & -0.079 & [-0.200, +0.037] & 1.000\\
MT-Bench & 0 & 0.900 & +0.026 & [-0.079, +0.140] & 1.000\\
MT-Bench & 0 & 0.925 & +0.084 & [-0.040, +0.223] & 1.000\\
MT-Bench & 0 & 0.950 & +0.065 & [-0.031, +0.162] & 1.000\\
MT-Bench & 1 & 0.900 & NA & NA & 0.038\\
MT-Bench & 1 & 0.925 & +0.005 & [-0.027, +0.037] & 0.996\\
MT-Bench & 1 & 0.950 & +0.042 & [-0.010, +0.095] & 1.000\\
Arena & 0 & 0.900 & -0.562 & [-0.827, -0.330] & 1.000\\
Arena & 0 & 0.925 & -0.397 & [-0.646, -0.084] & 1.000\\
Arena & 0 & 0.950 & -0.540 & [-0.807, -0.245] & 1.000\\
Arena & 1 & 0.900 & +0.210 & [+0.121, +0.310] & 1.000\\
Arena & 1 & 0.925 & +0.225 & [+0.133, +0.342] & 1.000\\
Arena & 1 & 0.950 & +0.140 & [+0.024, +0.318] & 1.000\\
\bottomrule\end{tabular}
\caption{Retrospective equal-coverage size differences for destination minus score-gap under the same projection. Negative differences favor destination on cardinality. NA indicates an unsupported target on the original curve; bootstrap support gives the fraction of 2000 paired resamples supporting both methods.}\label{tab:retrospective}\end{table}

\paragraph{Controlled topology and path resolution.}\phantomsection\addcontentsline{toc}{subsection}{Controlled topology and path resolution}

We vary five training graphs (complete, degree-four ring, three four-item cliques joined by bridges, star, and two degree-four communities joined by a degree-preserving edge switch), three assignments of scores to vertices (ordered, interleaved, and fixed shuffled), score scales $s\in\{0.75,1.5,3\}$, and training sizes 1200 and 4800. This gives 90 configurations. Scores are a decreasing linear sequence on $[-s,s]$ with independent Gaussian jitter of standard deviation $0.025s$, sorted before assignment. Each configuration uses four exploratory replicates followed by twenty independently seeded confirmation replicates. Every configuration is retained in the confirmation study. Calibration, validation, and test contain 1000, 1000, and 10000 independent comparisons, respectively, with the same uniform distribution over all unordered pairs and Bradley--Terry outcomes. All methods use the same folds and either common $k=0$ or common $k=1$.

A population control replaces empirical edge probabilities by their Bradley--Terry values. For a fixed score vector, every connected training graph then has the same stationary distribution $\pi_i\propto e^{\theta_i}$. Thus score-gap is unchanged while spectral costs may change. The ring and degree-four community graph additionally match the number of edges and every vertex degree. This control identifies dependence on the kernel separately from estimation error; it does not by itself imply a statistical advantage.

For the synthetic geometry comparison, the known Bradley--Terry law gives the exact future-pair compatibility of every display. We interpolate only between adjacent nonnegative cost thresholds to compare expected cardinality at compatibility 0.90. These randomized-mixture curves are diagnostics of the cost table, not selection rules available to a user. A target below the compatibility of the zero-radius display is unavailable. With a non-irreducible fitted kernel, all methods return the full display; such cases remain in the fixed-level and validation analyses. All 1200 weak- and moderate-signal confirmation fits are irreducible; 104 of the 600 strong-signal fits are not.

Table~\ref{tab:mechanism-signal} summarizes differences from score-gap. To account for score realizations shared across configurations, we average paired differences within each confirmation replicate before computing Student-$t$ intervals across the twenty independent replicates. Weak- and moderate-signal geometry comparisons use all thirty cells at each signal level. Strong-signal geometry averages would condition on substantial availability losses, so the table reports only its fixed-level and validation results. The complete cell-level results retain support counts and Holm-adjusted tests for the family of 180 geometry contrasts.

\begin{table}[htbp]\centering\small

\begin{tabular}{lclll}\toprule

Signal $s$ & $k$ & Fixed $\alpha=.10$ & Validation target .90 & Exact .90 geometry\\\midrule

0.75 & 0 & -0.394 [-0.425, -0.363] & -0.363 [-0.398, -0.327] & -0.338 [-0.369, -0.306] \\

0.75 & 1 & +0.016 [-0.003, +0.035] & +0.045 [+0.023, +0.067] & +0.051 [+0.031, +0.071] \\

1.5 & 0 & -0.093 [-0.125, -0.061] & -0.026 [-0.058, +0.006] & -0.046 [-0.069, -0.022] \\

1.5 & 1 & +0.014 [-0.005, +0.033] & +0.053 [+0.027, +0.079] & +0.045 [+0.030, +0.060] \\

3 & 0 & +0.012 [-0.009, +0.032] & +0.034 [-0.005, +0.073] & -- \\

3 & 1 & -0.008 [-0.012, -0.005] & -0.003 [-0.009, +0.002] & -- \\

\bottomrule\end{tabular}

\caption{Destination minus score-gap in mean set cardinality, averaged equally over all graph, layout, and training-size configurations at each signal level. Brackets are unadjusted paired 95\% intervals over twenty independent replicate-level averages. Fixed-level and validation comparisons can have different achieved coverage. Exact .90 geometry uses the known simulation law and is reported only when all thirty cells have complete support.}\label{tab:mechanism-signal}\end{table}

\begin{figure}[htbp]\centering\includegraphics[width=\linewidth]{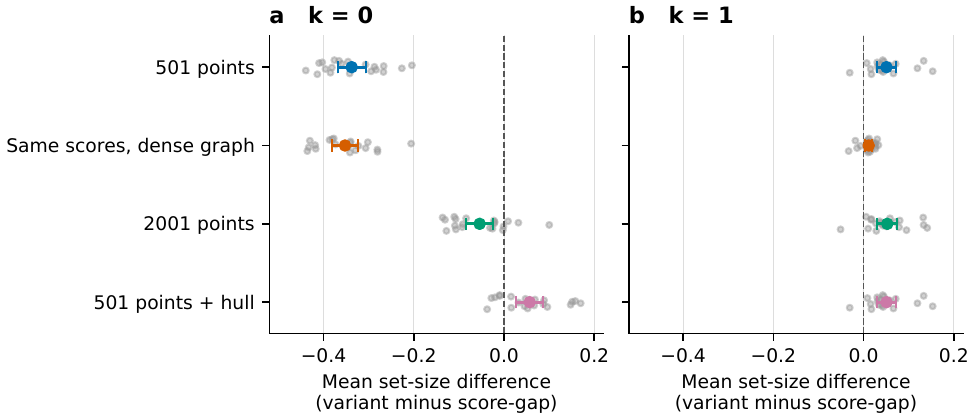}

\caption{Weak-signal mechanism comparison at exact compatibility 0.90. Each grey point averages all thirty configurations within one independent confirmation replicate; colored points and bars show means and Student-$t$ 95\% intervals over twenty replicates. The baseline and projection radius are shared. The 2001-point grid contains the original 501 points; the hull includes all ranks between a set's endpoints.}\label{fig:mechanism-ablation}\end{figure}

The weak-signal gain requires a resolution check. For all 600 weak-signal confirmation fits, we compare the original 501-point path with 2001 points, the contiguous hull of the original rank sets, and a complete-graph kernel reconstructed from the same fitted stationary scores. The latter has the same stationary distribution, to numerical error below $10^{-10}$, but replaces the original transition structure. Figure~\ref{fig:mechanism-ablation} compares all four with score-gap at exact compatibility 0.90.

With $k=0$, the mean cardinality difference is -0.338 [-0.369, -0.306] for the original grid, -0.054 [-0.084, -0.024] with 2001 points, and +0.057 [+0.027, +0.087] after taking the hull. Replacing the training graph while preserving its stationary scores gives -0.352 [-0.381, -0.324]. Thus much of the original gain is associated with ranks skipped by a finite grid, rather than an advantage specific to the observed graph. Projection largely removes this difference. The calibration theorem holds for each fixed grid, but validity does not identify the source of a cardinality gain.

\paragraph{Resolution on preference data.}\phantomsection\addcontentsline{toc}{subsection}{Resolution on preference data}

\begin{figure}[htbp]\centering\includegraphics[width=\linewidth]{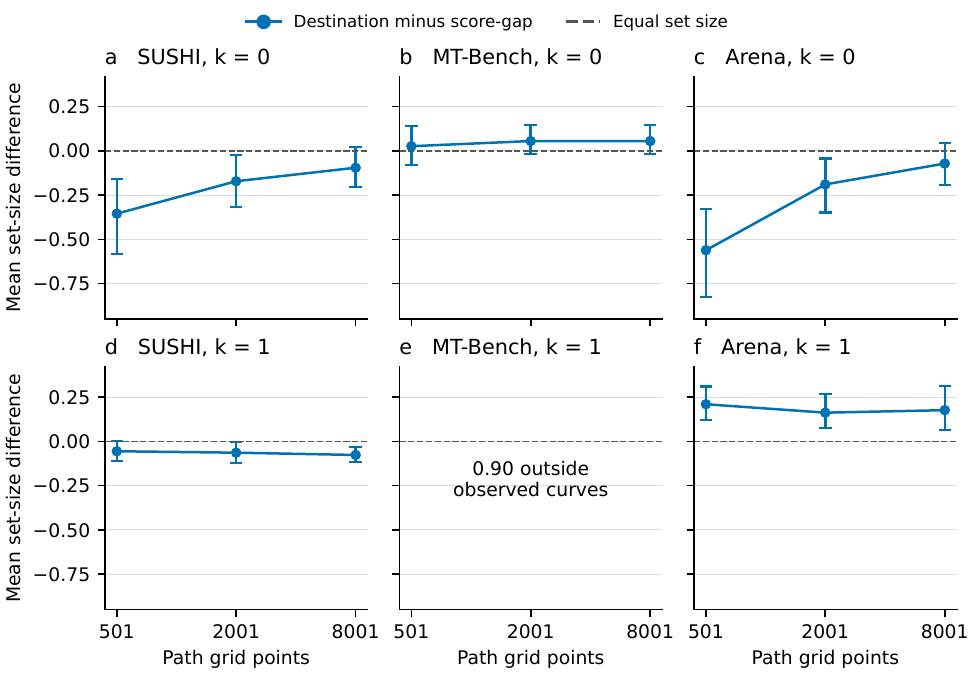}

\caption{Resolution sensitivity at empirical compatibility 0.90 on the same twelve splits per dataset. Values are destination minus score-gap in mean set cardinality; bars are paired bootstrap 95\% intervals. The zero line denotes equal cardinality. The MT-Bench $k=1$ curves do not attain this target. These retrospective mixtures describe empirical efficiency, not deployment selection or a new coverage guarantee.}\label{fig:real-resolution}\end{figure}

We repeat the resolution and graph-replacement comparisons on all thirty-six saved real-data fits, retaining the original folds, thirteen nominal levels, and both common projection radii. Grids of 501, 2001, and 8001 points share the range $[-7,7]$. Figure~\ref{fig:real-resolution} uses retrospective interpolation of the mean test curves at empirical compatibility 0.90. The 2000 paired bootstrap draws resample the same twelve split IDs as the earlier equal-coverage analysis, so the original 501-point results agree exactly. Intervals describe split variability conditional on each dataset and are unadjusted; unavailable targets are not extrapolated. All targets 0.90, 0.925, and 0.95 and all graph-replacement/hull results are retained in the accompanying numerical results.

\begin{table}[htbp]\centering\small\begin{tabular}{lclll}\toprule

Data & $k$ & 501 points & 2001 points & 8001 points\\\midrule

SUSHI & 0 & -0.355 [-0.581, -0.157] & -0.172 [-0.317, -0.025] & -0.095 [-0.206, +0.023]\\

SUSHI & 1 & -0.056 [-0.109, +0.001] & -0.064 [-0.124, -0.005] & -0.077 [-0.116, -0.032]\\

MT-Bench & 0 & +0.026 [-0.079, +0.140] & +0.055 [-0.019, +0.146] & +0.055 [-0.019, +0.146]\\

MT-Bench & 1 & NA & NA & NA\\

Arena & 0 & -0.562 [-0.827, -0.330] & -0.190 [-0.349, -0.043] & -0.072 [-0.194, +0.045]\\

Arena & 1 & +0.210 [+0.121, +0.310] & +0.162 [+0.074, +0.266] & +0.176 [+0.064, +0.311]\\

\bottomrule\end{tabular}\caption{Numerical values for Figure~\ref{fig:real-resolution}. All reported original points have full common bootstrap support; MT-Bench $k=1$ is unavailable.}\label{tab:real-resolution}\end{table}

At 8001 points, the unprojected SUSHI and Arena intervals include zero. Taking the contiguous hull similarly removes their clear cardinality advantage. The projected SUSHI comparison retains a small reduction at the finer grids, while Arena favors score-gap. These controls qualify the scope of the efficiency claim: compactness of the finite-grid construction and benefits from the original graph geometry are distinct empirical questions.

\paragraph{Core--periphery graphs and query allocation.}\phantomsection\addcontentsline{toc}{subsection}{Core--periphery graphs and query allocation}
The original destination-tilt cost can allocate interval expansion differently
across objects with the same score separation. Consider a six-item clique
with six peripheral items, each joined to two core items. Every core item has
degree seven and every peripheral item degree two. A peripheral-emphasizing
query law assigns unordered pair $\{a,b\}$ probability proportional to
$1/(d_a d_b)$, where $d_a$ is its degree in the fixed comparison design.
This represents an evaluation round directed toward objects with fewer
comparison partners. Uniform all-pair, degree-product, and uniform
observed-edge query laws provide controls. Training comparisons are uniform
on the design edges; calibration, validation, and test share the same chosen
query law. Query allocation is fixed independently of their outcomes.

Population exploration uses six graph families, three score layouts, three
signal levels, and three score-perturbation seeds. For reversible kernels,
the stationary formula above locates every rank crossing by a quadratic
equation. Numerical cost minimization between these crossings avoids
discretized-rank omissions. A fourfold refinement of the minimization
partition gives identical costs in the complete, star, and core--periphery
verification cases.

The core--periphery hypothesis is then evaluated using independent seeds and
finite training samples. Three layouts, three signal levels, two training
sizes (1200 and 4800), and twenty seed blocks give 360 fitted kernels. Each
fit uses 1000 calibration, 1000 validation, and 10000 test comparisons for
each query law. The destination path and Markov KL are unchanged. Every
family receives the same $k=0$ or $k=1$ projection and a contiguous hull;
reported size therefore equals span plus one. We evaluate both 2001 and
8001 path points. Exact compatibility comparisons mix adjacent nested
displays using the known BT law; fixed-$\alpha$ and independently
validation-selected operating points are also retained.

\begin{table}[htbp]
\centering
\small
\begin{tabular}{lrr}
\toprule
Comparator & Spectral minus comparator, $k=0$ & $k=1$\\
\midrule
Score-gap & $-0.909\;[-0.979,-0.839]$ & $-0.387\;[-0.433,-0.341]$\\
Rank-radius & $-0.520\;[-0.577,-0.462]$ & $-0.491\;[-0.529,-0.454]$\\
Same-score dense spectral & $-0.733\;[-0.797,-0.668]$ & $-0.318\;[-0.366,-0.271]$\\
Degree-scaled score-gap & $-0.189\;[-0.249,-0.129]$ & $-0.057\;[-0.078,-0.035]$\\
\bottomrule
\end{tabular}
\caption{Contiguous interval-size differences at compatibility 0.90 under
peripheral-emphasizing queries. Weak and moderate signals give 240 fits with
complete target support. Differences are averaged over twelve configurations
within each seed block, followed by a paired Student-$t$ 95\% interval over
twenty blocks. All eight differences pass Holm adjustment across the 32
pooled query/projection/comparator tests.}
\label{tab:query-mechanism}
\end{table}

For weak and moderate signals (0.75 and 1.5), all 240 fits are irreducible
and support the target. Mean sizes at compatibility 0.90 and $k=0$ are
4.435 for the original spectral kernel, 5.344 for score-gap, 4.955 for
rank-radius, and 5.168 for a complete-graph kernel reconstructed from
exactly the same fitted stationary scores. The last control preserves
the fitted order and score separations. A degree-scaled score-gap baseline,
which multiplies each item's costs by $\sqrt{d_i/\bar d}$ using its training
kernel degree, gives size 4.624. The pooled differences and paired intervals
appear in Table~\ref{tab:query-mechanism}. All signal-specific contrasts are
also retained with a separate 96-test Holm correction; the weak-signal
degree-scaled contrast alone does not pass that correction.

With fixed $\alpha=0.10$ and $k=0$, spectral/score-gap test compatibility
is 0.9085/0.9105 and mean size is 4.498/5.415. With common $k=1$ and
validation-based choice of nominal level within each fixed cost family,
test compatibility is 0.91176/0.91180 and size is 4.602/4.973. This chooses
operating levels rather than selecting among cost families.
Increasing resolution from 2001 to 8001 changes the mean equal-coverage
spectral size by $+0.0091$ ranks at $k=0$ and $+0.0016$ at $k=1$.
The same query experiment at strong signal (3.0) includes 120 fits, of
which fifteen are nonirreducible: fourteen at training size 1200 and one
at 4800. Full-display fallbacks are retained for every method. Exact-target
comparisons are unavailable for these fits; seven seed blocks have complete
support across the six strong-signal configurations.

\begin{figure}[htbp]
\centering
\includegraphics[width=\linewidth]{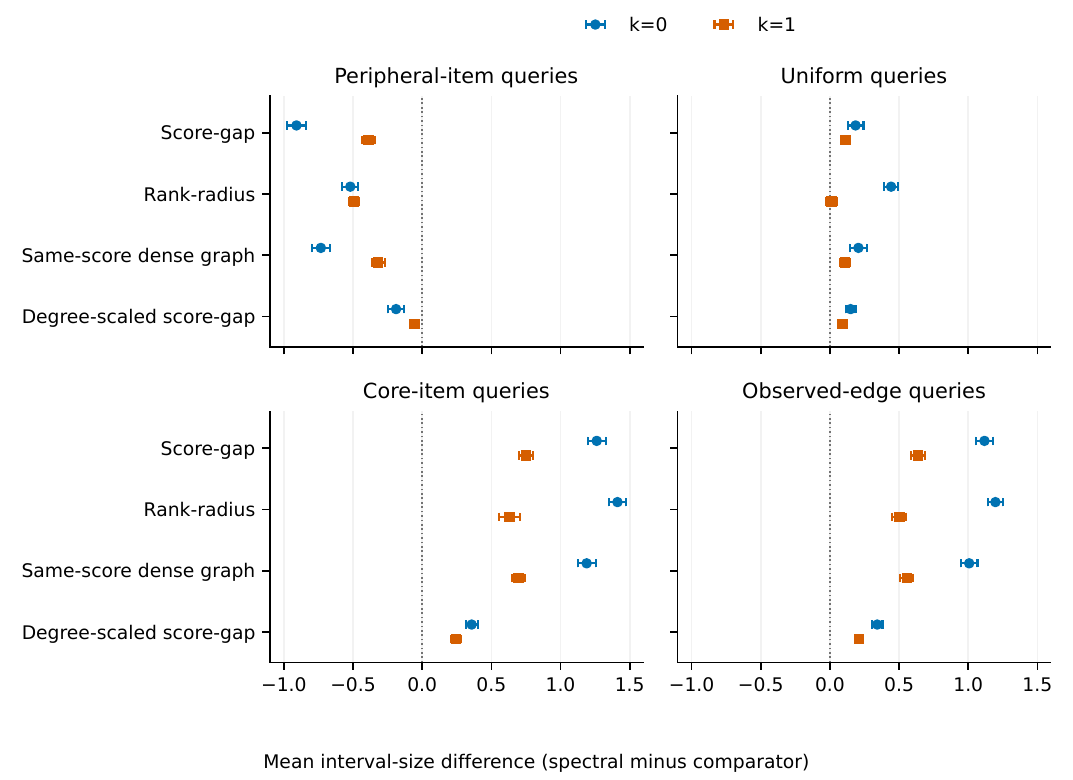}
\caption{Query allocation changes the benefit of spectral geometry on the
same core--periphery design. Every display is a contiguous interval.
Points are spectral-minus-comparator size differences at compatibility
0.90, with paired 95\% intervals over twenty independent seed blocks,
aggregating weak/moderate-signal configurations within each block.
Negative differences indicate shorter spectral intervals. Core-emphasizing
and observed-edge queries reverse the peripheral-query result.}
\label{fig:query-mechanism}
\end{figure}

\paragraph{Local crossing costs.}\phantomsection\addcontentsline{toc}{subsection}{Local crossing costs}
The graph--query interaction has a local interpretation within the original
score. Define $I_i=\sum_a\pi_a P_{ai}(1-P_{ai})$. Expanding each row KL at
zero gives
\[
\Delta(Q_i(\lambda),P)=|\lambda|\sqrt{I_i}+O(\lambda^2).
\]
Indeed, the row derivative is $P_{ab}(\mathbf 1\{b=i\}-P_{ai})$, and its
quadratic KL coefficient is $P_{ai}(1-P_{ai})/2$. Stationary row weights
change only the third-order remainder because row KL and its first
derivative vanish at zero. For a reversible kernel, the relative-score
derivative is $1+P_{ii}-P_{ji}$. Hence a nearby crossing between $i$ and $j$
has the first-order cost approximation
\[
\frac{|\log(\pi_j/\pi_i)|\sqrt{I_i}}{1+P_{ii}-P_{ji}}.
\]
Kernel-dependent cost and response factors therefore modify score-gap
geometry. The query law determines which crossings calibration must
accommodate. Figure~\ref{fig:query-mechanism} tests this interaction by
varying queries while retaining the graph, and by replacing the graph
while retaining fitted stationary scores.

\paragraph{Global compatibility at matched coverage.}\phantomsection\addcontentsline{toc}{subsection}{Global compatibility at matched coverage}
We evaluate the full-leaderboard requirement on all 240 weak/moderate-signal
core--periphery fits above, retaining both projections and all four query
laws. Every method uses a contiguous hull. The global score uses exact
perfect-matching checks for the queried winner--loser relation. At each
finite cost threshold, the known BT law gives both local and global
compatibility probabilities. Mixing adjacent nested displays matches each
target separately, allowing a direct comparison under the stronger event.

For peripheral-emphasizing queries and $k=0$, the spectral display matched
to local compatibility 0.90 has global compatibility 0.8904. Matching
global compatibility to 0.90 increases its mean size from 4.435 to 4.587.
Score-gap and rank-radius have sizes 5.344 and 4.955 at the same global
target. Spectral intervals are thus 14.2\% and 7.4\% shorter, respectively,
after paying the cost of the full-leaderboard requirement. At $k=1$, the
local and global targets give the same operating points in these fits.

\begin{table}[htbp]
\centering
\small
\begin{tabular}{ccrr}
\toprule
Global target & $k$ & Spectral minus score-gap & Spectral minus rank-radius\\
\midrule
0.90 & 0 & $-0.757\;[-0.825,-0.688]$ & $-0.367\;[-0.418,-0.317]$\\
0.90 & 1 & $-0.387\;[-0.433,-0.341]$ & $-0.491\;[-0.529,-0.454]$\\
0.95 & 0 & $-0.529\;[-0.635,-0.423]$ & $-0.273\;[-0.324,-0.222]$\\
0.95 & 1 & $-0.386\;[-0.451,-0.321]$ & $-0.497\;[-0.542,-0.452]$\\
\bottomrule
\end{tabular}
\caption{Contiguous interval-size differences at equal global compatibility
under peripheral-emphasizing queries. Pointwise paired 95\% intervals use
twenty independent seed blocks, each averaging twelve configurations.
All 240 fits support both targets. Matching uses the known simulation law.}
\label{tab:global-matched}
\end{table}

With finite-sample conformal calibration at $\alpha=0.10$, the distinction
also affects predictions. Local calibration gives mean local/global test
compatibility 0.9085/0.8968. Calibrating the global score instead gives
global test compatibility 0.9104 and increases mean size from 4.498 to
4.650. The paired size increase is 0.153 ranks (95\% interval
$[0.120,0.185]$), and the global test-compatibility increase is 0.0136
($[0.0103,0.0168]$). In 88 of 240 locally calibrated fits, an outcome with
positive query probability is locally compatible but has no leaderboard extension.
Ordinary feasibility remains one because the fitted permutation is included.

The other query laws retain the direction of the earlier results. At global
target 0.90 and $k=0$, spectral-minus-score-gap size is $+0.306$ for uniform
queries, $+1.289$ for core-emphasizing queries, and $+1.150$ for observed-edge
queries. Corresponding $k=1$ differences are $+0.113$, $+0.750$, and $+0.638$.
The graph--query interaction therefore persists when compatibility requires
a complete leaderboard, rather than an isolated pairwise assignment.

\paragraph{Projection saturation on MT-Bench.}\phantomsection\addcontentsline{toc}{subsection}{Projection saturation on MT-Bench}
The projection-floor result identifies a regime where the score geometry
cannot affect the calibrated output. With six items and $k=1$, the minimum
mean interval size is $3-2/6=8/3$. The zero-radius display already supports
every observed direction consistent with the fitted order and every
adjacent-rank reversal. On the twelve MT-Bench splits, this display has
mean test compatibility 0.9105. Its minimum compatibility exceeds 0.90,
so no nonnegative-radius member of this projected family, nor any mixture
of those members, can attain mean compatibility exactly 0.90.

We compare all cost families on the same twelve splits with 8001 spectral
path points and contiguous hulls. At $\alpha=0.10$ and $k=1$, nine splits
have zero conformal radius for every family; on these splits all methods
return exactly the same fitted-rank bands. Table~\ref{tab:mt-projection}
shows how the common projection changes both width and decisiveness.

\begin{table}[htbp]
\centering
\small
\begin{tabular}{lcrrr}
\toprule
Method & $k$ & Test compatibility & Mean size & Weighted decisiveness\\
\midrule
Spectral & 0 & 0.9160 & 2.681 & 0.5364\\
Score-gap & 0 & 0.9155 & 2.583 & 0.6052\\
Spectral & 1 & 0.9164 & 2.708 & 0.4024\\
Score-gap & 1 & 0.9202 & 2.750 & 0.3986\\
\bottomrule
\end{tabular}
\caption{MT-Bench with refined paths, contiguous sets, and a common
projection. All entries average the same twelve splits at fixed
$\alpha=0.10$. These results are separate from the original 501-point table.}
\label{tab:mt-projection}
\end{table}

The spectral-$k=1$ versus score-gap-$k=0$ size difference decomposes
exactly as
\[
\underbrace{0.1250}_{\text{different projections}}
=\underbrace{-0.0417}_{\text{common }k=1}
+\underbrace{0.1667}_{\text{score-gap projection effect}}.
\]
For weighted decisiveness the same decomposition is
$-0.2029=+0.0038-0.2067$. Thus unequal projection explains the large
decisiveness difference in that comparison. With $k=0$ for both methods,
score-gap still has higher decisiveness at the fixed nominal level.

To examine attainable coverage without a sparse nominal-level grid, we
evaluate every calibration order-statistic index $1,\ldots,m+1$ on each
real-data split; the last index gives the full display. For each method,
we average the resulting test-coverage/size curves across splits and
interpolate adjacent aggregate operating points. The 2000 paired split
bootstrap draws are shared across methods and targets. This retrospective
comparison measures efficiency along the full calibration-index curve,
conditional on the observed datasets; it does not tune deployment using
test labels.

\begin{table}[htbp]
\centering
\small
\begin{tabular}{lcrr}
\toprule
Data & $k$ & Spectral minus score-gap & Spectral minus rank-radius\\
\midrule
SUSHI & 0 & $-0.133\;[-0.284,0.009]$ & $-0.078\;[-0.231,0.163]$\\
SUSHI & 1 & $-0.030\;[-0.106,0.012]$ & $+0.027\;[-0.031,0.142]$\\
MT-Bench & 0 & $+0.016\;[-0.105,0.205]$ & $-0.140\;[-0.318,0.040]$\\
MT-Bench & 1 & Unattainable & Unattainable\\
Arena & 0 & $+0.055\;[-0.143,0.175]$ & $+0.974\;[0.738,1.236]$\\
Arena & 1 & $+0.212\;[0.079,0.340]$ & $+0.463\;[0.212,0.685]$\\
\bottomrule
\end{tabular}
\caption{Mean contiguous interval-size differences at empirical
compatibility 0.90 along the full calibration-index curves, with 8001
path points. Brackets are paired bootstrap 95\% intervals. Unattainable
means that the target lies below the zero-radius coverage floor.
All 2000 resamples support every reported finite contrast.}
\label{tab:full-calibration-curves}
\end{table}

All three real-data training graphs are complete in these splits. Replacing
the original kernel with a complete BT kernel having exactly the same
fitted stationary scores changes fewer than 1\% of item--rank membership
indicators at the fixed nominal level. These datasets consequently differ
from the degree-heterogeneous core--periphery design in which the positive
graph--query effect is measured.

The zero-radius criterion also yields a computational shortcut when its
zero-set condition is certified by the numerical builder. Across 1728
checks covering both path implementations, both projections, hull/no hull,
and three nominal levels, lazy and full evaluation give identical radii
and membership matrices. The original 501-point tables use full evaluation
because floating-point identity costs need not be exactly zero. The refined
MT-Bench builder skips intervention evaluation in nine of twelve $k=1$
splits at $\alpha=0.10$, returning the same bands as full evaluation.

\paragraph{Bootstrap replication sensitivity.}\phantomsection\addcontentsline{toc}{subsection}{Bootstrap replication sensitivity}
We varied the number of training bootstrap replicates over
$B\in\{10,25,50,100,200\}$ while keeping the destination-tilt construction
and the original projection rule fixed.  The rule uses the 0.90 bootstrap
quantile of each item's absolute rank displacement and selects the
smallest integer $k$ covering at least 90\% of items.  The four BT settings
have $(n,m_{\rm tr})=(10,1000)$ and $(20,2000)$ on complete comparison
graphs, and $(20,2000)$ and $(20,500)$ on sparse graphs.  A sparse graph
contains a spanning path and includes each remaining edge independently
with probability 0.15.  Comparisons sample its edges uniformly, with
BT outcomes generated from an equally spaced ability sequence on
$[-1.5,1.5]$, plus independent $N(0,0.25^2)$ perturbations and centering.
Each setting uses 30 independent seeds, 600 calibration comparisons,
5000 test comparisons, and nominal coverage 0.90.  Within each seed,
all five counts share the training, calibration, and test samples and
nested bootstrap resamples.  Every count is evaluated; the experiment
does not select $B$ from calibration or test outcomes.

All 120 fitted datasets completed, yielding 600 calibrated displays.
Mean test compatibility across the 20 setting/count combinations ranges
from 0.9059 to 0.9811.  Averaging the exact BT probabilities of compatible
ordered pairs gives a corresponding range of 0.9042--0.9815; this second
calculation removes test-sampling noise while retaining training and
calibration variability.  Table~\ref{tab:ve8l-bootstrap} compares the
original $B=25$ with $B=200$.  The absolute change in mean cardinality is
at most 0.135 ranks across these settings.  The paired 95\% intervals for
the changes are $[-0.158,0.205]$, $[-0.171,0.114]$,
$[-0.325,0.055]$, and $[-0.392,0.439]$, in table order.
Individual selections can still vary: $k$ changes between $B=25$ and
$B=200$ on 6, 7, 5, and 15 of the 30 seeds, respectively.
The small-training sparse setting selects a larger projection
($\bar k=5.23$ at both counts), producing wider sets and more conservative
compatibility than the dense settings.

\begin{table}[htbp]
\centering\small
\begin{tabular}{lrrrrr}
\toprule
Setting & $m_{\rm tr}$ & Cov., 25 & Cov., 200 & Size, 25 & Size, 200\\
\midrule
Dense, $n=10$ & 1000 & 0.9113 & 0.9131 & 3.967 & 3.990\\
Dense, $n=20$ & 2000 & 0.9071 & 0.9069 & 6.637 & 6.608\\
Sparse, $n=20$ & 2000 & 0.9312 & 0.9280 & 6.475 & 6.340\\
Sparse, $n=20$ & 500 & 0.9789 & 0.9788 & 9.793 & 9.817\\
\bottomrule
\end{tabular}
\caption{Bootstrap sensitivity at fixed nominal coverage 0.90. Entries
are means across 30 independent seeds. ``25'' and ``200'' denote the
number of bootstrap replicates; size is average rank-set cardinality.
Figure~\ref{fig:ve8l-bootstrap} shows all five counts with uncertainty.}
\label{tab:ve8l-bootstrap}
\end{table}

\begin{figure}[htbp]
\centering
\includegraphics[width=\linewidth]{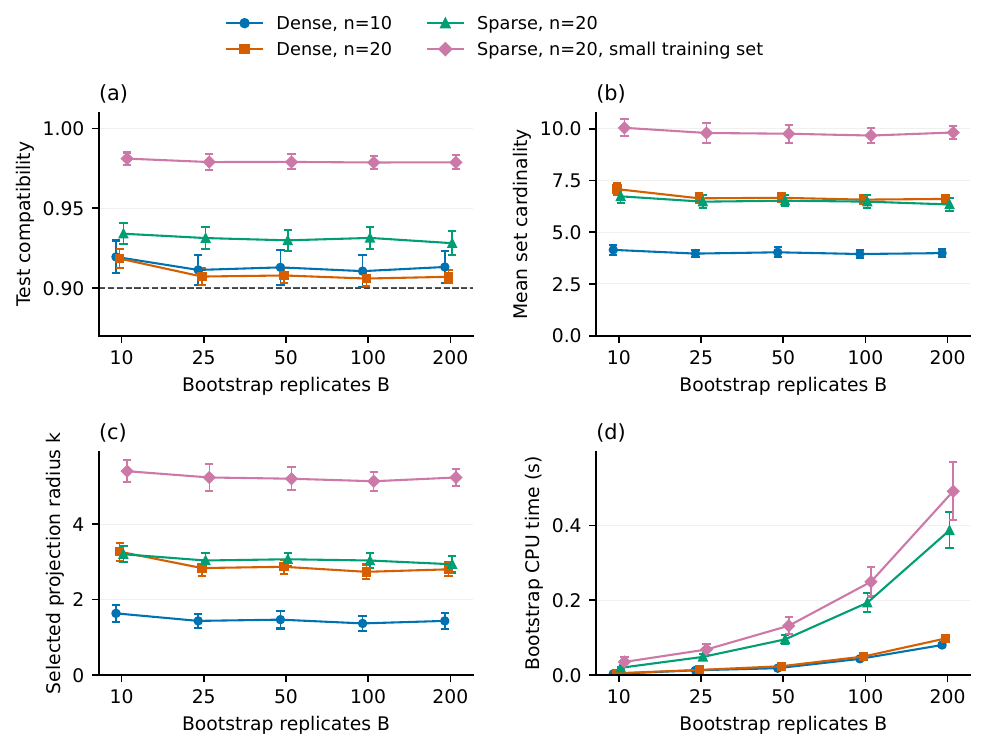}
\caption{Effect of the training bootstrap count on compatibility,
cardinality, selected projection radius, and bootstrap CPU time.
Points are seed means and error bars are pointwise Student-$t$ 95\%
intervals across 30 independent seeds per setting.  Counts share paired
samples; slight horizontal offsets separate overlapping error bars.
The dashed line marks nominal coverage 0.90.  CPU times measure each
bootstrap calculation from scratch and exclude the spectral table;
the operating-system CPU timer has 15.625 ms resolution.
These sensitivity runs use four single-threaded workers, so their CPU
times are distinct from the sequential wall-clock benchmark in
Table~\ref{tab:ve8l-runtime}.}
\label{fig:ve8l-bootstrap}
\end{figure}

All bootstrap ranking fits met the stationary solver's stopping rule.
Among the 1,052,100 destination-tilt solves, 374 reached the unchanged
100,000-iteration cap, across eight sparse fitted datasets.  The largest
stationarity residual was $1.07\times10^{-6}$; the remaining fits had
no cap hits.  All fitted datasets, including these eight, are retained in
the coverage and size summaries.  The conformal argument applies to
the numerical table fixed before calibration, including its finite-grid
and solver approximation.

\clearpage
\paragraph{Local and global scoring at larger batch sizes.}\phantomsection\addcontentsline{toc}{subsection}{Local and global scoring at larger batch sizes}
We extended the single-threaded timing comparison to $n=100,200,300$,
three seeds per size, and batches of 128 and 512 BT comparisons.  The
128 comparisons form a prefix of the 512 comparisons for each seed.
All runs use the original destination-tilt implementation with $G=501$,
$\lambda\in[-7,7]$, and $k=1$.  Both scores use exactly the same table
and comparison batch.  Each pair is scored separately, including repeated
pairs; there is no pair-score cache in these timings.  Each phase runs in
a fresh subprocess, with one BLAS thread, on an Intel i7-13620H CPU under
Windows, Python 3.11.5, and NumPy 1.26.4.  Wall times exclude interpreter
startup, loading inputs, and writing outputs.  Global scoring has a
90-second phase budget; local scoring has a 30-second budget.

\begin{table}[htbp]
\centering\small
\begin{tabular}{rrrrr}
\toprule
$n$ & Comparisons & Local (s) & Global (s) & Global completed\\
\midrule
100 & 128 & 0.0129 (0.0062) & 5.830 (0.511) & 3/3\\
100 & 512 & 0.0254 (0.0065) & 24.688 (3.481) & 3/3\\
200 & 128 & 0.0244 (0.0113) & 30.280 (1.452) & 3/3\\
200 & 512 & 0.0519 (0.0132) & $>90$ in each run & 0/3\\
\bottomrule
\end{tabular}
\caption{Wall-clock scoring times after the table is constructed.
Completed times are means with seed SDs in parentheses, over three seeds.
All local runs completed.  The three censored global runs processed at
least 279, 376, and 359 of the requested 512 comparisons before their
90-second limits.  The limits are lower bounds, not completed runtimes.}
\label{tab:ve8l-runtime}
\end{table}

For these dense BT workloads, a 90-second scoring budget accommodates
512 global comparisons at $n=100$, but not at $n=200$; local scoring at
$n=200$ takes about 0.052 seconds.  With 128 comparisons, global scoring
at $n=200$ still completes in about 30.3 seconds.  The practical choice
therefore depends on batch size as well as item count and available
computation.  The local or global target is chosen before calibration.

The $n=100$ and $n=200$ tables are unchanged copies of the tables from the
earlier three-seed construction benchmarks.  Those one-time construction
costs are 44.619 (SD 2.574) and 205.204 (SD 18.836) seconds, respectively.
The new scoring batches are separate from those earlier timing batches.
For $n=300$, we generated three new dense BT training samples, each of
size $10\binom{300}{2}$, and imposed a five-minute construction budget.
All three constructions exceeded this budget.  The final progress
records contain 57,050, 53,000, and 56,700 completed stationary solves
out of 150,300 required solves.  Dependent scoring stages were skipped
because the tables were incomplete.  These records identify construction,
in addition to global scoring, as a substantial cost at larger $n$;
they do not assign a completed runtime to the unfinished tables.

\end{document}